\documentclass{JFM-FLM_Au}

\usepackage{graphicx}
\usepackage{epstopdf, epsfig, amsmath}
\usepackage{xcolor}
\usepackage{bm}
\usepackage{amsmath}

\lefttitle{Tian Long and Jie Zhang}
\righttitle{Journal of Fluid Mechanics}

\title{Why does added mass govern viscous-force partitioning on ellipsoids?}

\author{Tian Long\aff{1} \and Jie Zhang\aff{1}}

\affiliation{\aff{1}State Key Laboratory for Strength and Vibration of Mechanical Structures, School of Aerospace, Xi’an
Jiaotong University, Xi’an, Shaanxi 710049, PR China}

\corresau{Jie Zhang, \email{j\_zhang@xjtu.edu.cn}}

\begin{document}
\maketitle

\begin{abstract}
How the viscous-pressure force is related to the viscous-stress force on a nonspherical body remains unresolved beyond restricted creeping-flow results. Here, combining numerical simulations with an analytical derivation, we establish an exact geometric identity for ellipsoidal bodies in unbounded incompressible flows: along each principal axis, the ratio of the viscous-pressure to viscous-stress force is precisely the corresponding inviscid added-mass coefficient. This relation is independent of Reynolds number, interfacial mobility, flow inhomogeneity and even unsteadiness, and extends to arbitrarily oriented ellipsoids through the added-mass tensor. Numerical simulations of oblate, prolate and triaxial ellipsoids corroborate the analytical predictions over a broad range of flow and interfacial conditions. We show that this unexpected correspondence originates from a geometric property of ellipsoids: the auxiliary potential varies linearly with the corresponding coordinate over the entire surface, making the viscous-force partition mathematically equivalent to the inviscid added-mass response. The previously established one-half law for spheres (\textit{Long, Ni, Zhang, Phys. Rev. Lett., 2026}) emerges as the isotropic limit of this general identity. Beyond ellipsoids, composite-spheroid calculations reveal how departures from this geometric identity arise through the weighting and cancellation of local shear stresses.
\end{abstract}


\section{Introduction}
\label{sec1_intro}

The hydrodynamic force on a particle, drop or bubble provides the mechanical link through which a dispersed body exchanges momentum with the surrounding fluid, and is therefore central to the modelling of multiphase flows \citep{mathai2020bubbly,ma2025kolmogorov}. Although this force is conventionally separated into pressure and viscous-stress contributions, $\bm F_p$ and $\bm F_\mu$, such a decomposition does not distinguish the physical origins of the pressure force. In an incompressible Newtonian flow, $\bm F_p$ contains an inertial contribution $\bm F_{pu}$ and a viscous contribution $\bm F_{p\mu}$, which arise from different terms in the momentum equation and may obey very different scalings \citep{chang1992Spheroid,graham2019decomposition,savelli2026observation,unglehrt2023decomposition}. Isolating $\bm F_{p\mu}$ reveals a remarkable property for a spherical body: we recently showed that
$\bm F_{p\mu}=\bm F_\mu/2$ in an unbounded incompressible flow, independently of Reynolds number, interfacial mobility, flow inhomogeneity and unsteadiness \citep{long2026spherical}. Thus, changes in the surrounding dynamics may alter the magnitudes of both forces without changing their ratio. For a sphere, this geometry-imposed ratio is exactly one-half, giving rise to the one-half law.

This result raises a more fundamental question once spherical isotropy is broken: \emph{what replaces the factor $1/2$ for a non-spherical body?} A spheroid already provides a non-trivial setting, since different directions are geometrically inequivalent and a single scalar coefficient can no longer be expected a priori. Some clues are contained in classical low-Reynolds-number results. \citet{aoi1955steady} showed that, for a rigid spheroid translating along its symmetry axis in creeping flow, the partition between pressure and viscous-stress drag depends only on the aspect ratio. Because inertial pressure vanishes in this limit, this result also implies a geometry-dependent ratio between viscous-pressure and viscous-stress drag. \citet{masliyah1970numerical} subsequently found that the ratio of the total pressure drag to viscous-stress drag varies with Reynolds number once inertia becomes appreciable. More recently, \citet{ouchene2024orientation} related the creeping-flow pressure contribution to classical resistance shape factors and considered different orientations. These results establish that geometry leaves a clear signature on force partitioning in the Stokes regime, but they do not answer whether a flow-independent relation survives finite inertia, what geometric quantity determines it, or how such a relation should be formulated for a fully triaxial body. The corresponding question is even less clear for viscous drops and bubbles, for which previous studies of non-spherical bodies have focused primarily on the total force rather than on its viscous-pressure and viscous-stress components \citep{rastello2011drag,shi2026rise}.

Here we show that the spherical one-half law is the isotropic limit of a considerably more general geometric identity. Numerical simulations first reveal that, for spheroidal bubbles, drops and nearly rigid particles, the viscous-pressure to viscous-stress force ratio along a principal direction remains independent of Reynolds number and interfacial mobility even though the individual force components change substantially. More unexpectedly, the value of this ratio is found to coincide exactly with the corresponding \emph{inviscid added-mass coefficient}, a classical measure of the fluid inertia induced by body motion \citep{lamb1932hydrodynamics,korotkin2008added,magnaudet2000motion}. We then prove that this correspondence is not restricted to spheroids. For a general triaxial ellipsoid, the viscous-pressure and viscous-stress forces satisfy, in tensorial form,
\begin{equation}
    \bm F_{p\mu}=\mathbb{C}_A\cdot\bm F_\mu,
    \label{e1_tensor_identity}
\end{equation}
where $\mathbb{C}_A$ is the added-mass coefficient tensor of the same ellipsoid. Along each principal direction \(d\), equation~\eqref{e1_tensor_identity} reduces to $F_{p\mu}^{d}=C_dF_\mu^{d}$, with $C_d$ the corresponding added-mass coefficient. For a sphere, $\mathbb{C}_A=\mathbb{I}/2$, with $\mathbb{I}$ denoting the identity tensor, and the relation recovers $\bm F_{p\mu}=\bm F_\mu/2$. The relevant invariant is therefore not a universal scalar force ratio, but a geometry-dependent tensor that becomes isotropic only for a sphere.

The appearance of the added-mass tensor in a viscous-force partition is particularly striking because the two quantities originate from apparently unrelated dynamics. Added mass is an inviscid inertial property of the potential flow generated by body acceleration, whereas the relation between $\bm F_{p\mu}$ and $\bm F_\mu$ characterizes the partitioning of the viscous contribution to the instantaneous hydrodynamic force. We show that their equivalence originates from a common geometric structure. Both compare rigid-body translation with the potential flow induced by that translation, but through different physical measures: the viscous problem through the virtual power of the boundary shear stress, and the added-mass problem through the inertial response of the induced potential flow. For an ellipsoid, the auxiliary potential associated with translation along a principal direction is linear in the corresponding coordinate on the entire surface. This special property makes the two measures mathematically identical and leads directly to equation~\eqref{e1_tensor_identity}. Away from the principal axes, the tensorial identity remains exact, although an individual componentwise force ratio need not be geometry-only because the off-diagonal elements of $\mathbb{C}_A$ couple different components of $\bm F_\mu$. The geometric condition underlying this identity is not generally satisfied by non-ellipsoidal bodies; its breakdown and the resulting flow-dependent force partition are illustrated using composite spheroids.

The paper is organized as follows. Section~\ref{s2} formulates the force decomposition and introduces the auxiliary-potential identities that separate the roles of flow dynamics and body geometry. Section~\ref{s3} begins with the numerical discovery of the geometric relation for spheroids, establishes the exact tensorial identity for general ellipsoids, and subjects it to increasingly demanding tests involving shear, unsteadiness, fully three-dimensional flow and arbitrary orientation. Section~\ref{s4} examines the physical origin and scope of the viscous--inviscid equivalence. Numerical details and validation, the detailed spheroidal derivation, and the extension beyond perfect ellipsoids are provided in the appendices.

\section{Formulation and force identities}
\label{s2}

\subsection{Physical problem and force decomposition}
\label{s2.1}

\begin{figure}
    \centerline{\includegraphics[width=1.0\textwidth]{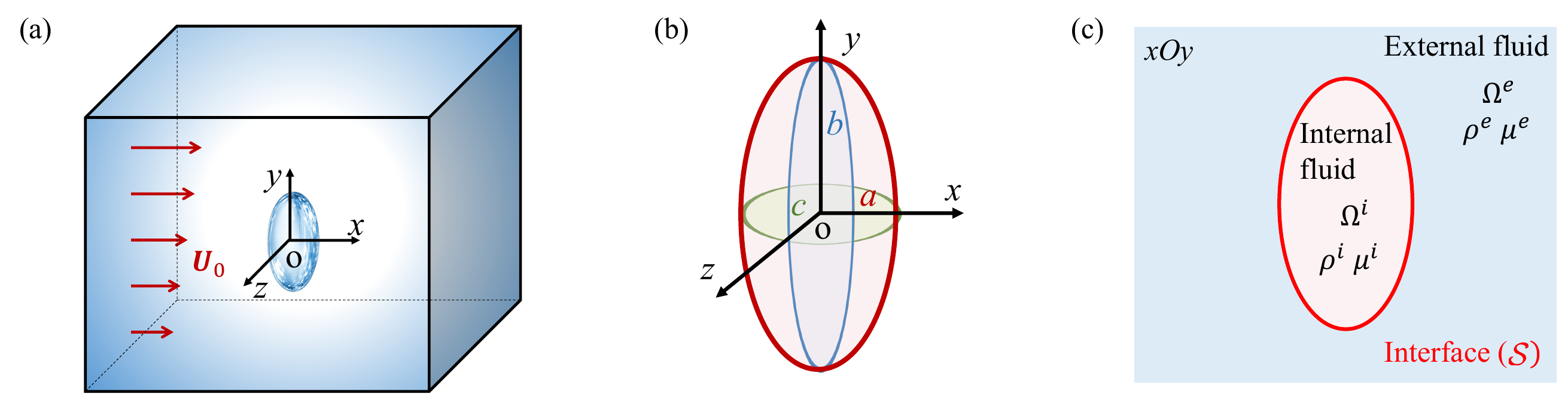}}
    \caption{Schematic of the ellipsoidal-drop configuration (not to scale). (a) Physical model of the flow problem. (b) Geometry of the ellipsoid, with principal semi-axes $a$, $b$ and $c$ aligned with the $x$, $y$ and $z$ directions, respectively. (c) Cross-section showing the prescribed interface $(\mathcal S)$ separating the internal ($\Omega^i$) and external ($\Omega^e$) fluids.}
    \label{f1_schematic}
\end{figure}

As shown in figure~\ref{f1_schematic}, we consider an ellipsoidal drop immersed in an unbounded incompressible flow. Its principal semi-axes are $a$, $b$ and $c$, aligned with the Cartesian directions $\bm e_x$, $\bm e_y$ and $\bm e_z$, respectively. The geometry is normalized such that $abc=1$, corresponding to the volume of a unit sphere. The interface $(\mathcal S)$ is prescribed to remain undeformed, with no body rotation or transverse drift. We adopt a reference frame translating with the drop, in which the interface remains stationary while the external flow passes around it and drives the internal motion. The undisturbed velocity field, denoted by $\bm U_0(x,y,z)$, may be homogeneous or inhomogeneous, allowing different flow configurations to be considered within the same framework. The interface separates the external and internal fluids, whose densities and dynamic viscosities are denoted by $(\rho^e,\mu^e)$ and $(\rho^i,\mu^i)$, respectively. In each phase, the velocity $\bm u^k$ and pressure $p^k$ satisfy
\begin{align}
\nabla\cdot\bm u^k &= 0, \label{e2.1}\\
\rho^k\left(
\frac{\partial\bm u^k}{\partial t}
+\bm u^k\cdot\nabla\bm u^k
\right)
&= -\nabla p^k+\nabla\cdot\mathbb T^k,
\label{e2.2}
\end{align}
where $k=e$ or $i$, and $\mathbb T^k=\mu^k[\nabla\bm u^k+(\nabla\bm u^k)^{\mathrm T}]$ is the viscous stress tensor. The two flows are coupled through the interfacial conditions
\begin{align}
\bm u^e\cdot\bm n &= \bm u^i\cdot\bm n=0, \nonumber\\
\bm n\times\bm u^e &= \bm n\times\bm u^i, \nonumber\\
\bm n\times(\mathbb T^e\cdot\bm n)
&= \bm n\times(\mathbb T^i\cdot\bm n),
\label{e2.3}
\end{align}
where $\bm n$ is the unit normal directed from the internal to the external fluid. The ellipsoidal geometry is prescribed rather than determined by a normal-stress balance.

Taking $2b$ and $U_0$ as the characteristic length and velocity, respectively, the problem is characterized by the external and internal Reynolds numbers, $Re^e=2\rho^e U_0b/\mu^e$ and $Re^i=2\rho^i U_0b/\mu^i$, together with the density and viscosity ratios, $\rho^*=\rho^i/\rho^e$ and $\mu^*=\mu^i/\mu^e$. By varying $\mu^*$, the same formulation covers bubbles, drops and rigid particles, with $\mu^* \to 0$ and $\mu^* \to \infty$ corresponding to the inviscid-bubble and rigid-particle limits, respectively. To limit the number of independent parameters in the numerical simulations, we set $Re^i=Re^e$ by adjusting $\rho^*$ for each prescribed pair $(Re^e,\mu^*)$, and denote their common value by $Re$ hereafter. This choice is made for the numerical parameter studies and is not required by the force identities derived below. Numerical details and validation tests are provided in Appendix~\ref{appA}, while the numerical solver and its implementation are described in our previous works \citep{zhang2025lift,wei2025sharp}.

The total hydrodynamic force is evaluated by integrating the external surface traction over $(\mathcal S)$. We therefore apply the pressure decomposition only to the external flow and omit the superscript $e$ hereafter. Starting from the momentum equation~\eqref{e2.2}, we decompose the pressure into inertial and viscous contributions, $p=p_u+p_\mu$. For an incompressible fluid of constant density and viscosity, the viscous term is solenoidal and the pressure Poisson equation is governed by the inertial terms. We accordingly define the inertial pressure $p_u$ as the solution of
\begin{equation}
\nabla^2 p_u
=
-\nabla\cdot\left[
\rho\left(
\frac{\partial\bm u}{\partial t}
+\bm u\cdot\nabla\bm u
\right)\right],
\label{e2.4}
\end{equation}
with the Neumann boundary condition on the interface $(\mathcal{S})$ determined by the normal projection of the inertial terms in the above equation. The remaining pressure, $p_\mu = p - p_u$, is identified as the viscous-pressure contribution \citep{zhang2019core}, which is harmonic in the external domain and satisfies the Neumann boundary condition $\nabla p_\mu \cdot \bm n = (\nabla \cdot \mathbb T) \cdot \bm n$ on $(\mathcal{S})$ together with $p_\mu \to 0$ at infinity. The resulting force decomposition follows directly from the surface traction:
\begin{align}
\bm F_p
&=
-\underbrace{\int_{(\mathcal S)}p_u\bm n\,dS}_{\bm F_{pu}}
-\underbrace{\int_{(\mathcal S)}p_\mu\bm n\,dS}_{\bm F_{p\mu}},
\nonumber\\
\bm F_\mu
&=
\int_{(\mathcal S)}\mathbb T\cdot\bm n\,dS,
\label{e2.5}
\end{align}
so that $\bm F=\bm F_{pu}+\bm F_{p\mu}+\bm F_\mu$. Here, $\bm F_{pu}$ and $\bm F_{p\mu}$ denote the inertial- and viscous-pressure forces, respectively, while $\bm F_\mu$ is the viscous-stress force. We use the superscript $d$ to denote the component of a force along an arbitrary unit vector $\bm e_d$, namely $F^d=\bm F\cdot\bm e_d$.

\subsection{Auxiliary potential and general force identities}
\label{s2.2}

The key to relating the two viscous contributions is to express them in terms of the same interfacial shear stress. Following the force-element analysis of \citet{chang1992potential}, we introduce an auxiliary potential $\phi_d$ in the external domain $\Omega^e$, satisfying
\begin{equation}
\nabla^2\phi_d=0
\qquad \text{in }\Omega^e,
\label{e3.3_auxiliary potenital}
\end{equation}
with the boundary conditions $\nabla\phi_d\cdot\bm n=-\bm e_d\cdot\bm n$ on $(\mathcal S)$ and $\phi_d\to0$, $\nabla\phi_d\to\bm0$ at infinity. Physically, $\phi_d$ is the potential associated with the flow induced by a body translating at unit velocity in the direction $-\bm e_d$ in an otherwise quiescent fluid. Applying the divergence theorem to the external momentum equation with $\nabla\phi_d$ as the test field gives the following force-element identity for the viscous-pressure contribution \citep{chang1992potential,long2026spherical}:
\begin{equation}
F_{p\mu}^d
=
\int_{(\mathcal S)}
\bm\tau\cdot\nabla\phi_d\,dS,
\label{e3.4_viscous_pressure}
\end{equation}
where $\bm\tau=-\mu\bm n\times\bm\omega$ denotes the effective boundary shear stress, and $\bm\omega=\nabla\times\bm u$ is the vorticity. For an unbounded incompressible flow, the viscous-stress force can also be expressed in terms of $\bm\tau$ as \citep{graham2019decomposition}
\begin{equation}
F_\mu^d
=
\int_{(\mathcal S)}
\bm\tau\cdot\bm e_d\,dS.
\label{e3.5_viscous_stress}
\end{equation}

Since $\bm\tau$ is tangential to the interface, only the tangential component of $\nabla\phi_d$ contributes to equation~\eqref{e3.4_viscous_pressure}. Introducing the surface gradient $\nabla_s=(\mathbb I-\bm n\bm n)\cdot\nabla$ and the coordinate $x_d=\bm x\cdot\bm e_d$, we can therefore write the two force components in the unified form
\begin{align}
F_{p\mu}^d
&=
\int_{(\mathcal S)}
\bm\tau\cdot\nabla_s\phi_d\,dS,
\nonumber\\
F_\mu^d
&=
\int_{(\mathcal S)}
\bm\tau\cdot\nabla_s x_d\,dS,
\label{eq:unified_force_integrals}
\end{align}
where $\nabla_s x_d=\bm e_d-(\bm e_d\cdot\bm n)\bm n$. Thus, the two forces differ only in the geometric weighting of the same flow-dependent surface shear stress: $\nabla_s\phi_d$ for the viscous-pressure force and $\nabla_s x_d$ for the viscous-stress force. In particular, if the auxiliary potential satisfies $\nabla_s\phi_d=C_d\nabla_s x_d$ over the entire interface, with $C_d$ a geometry-dependent constant, the two components satisfy $F_{p\mu}^d = C_d F_\mu^d$, yielding the force ratio $F_{p\mu}^d / F_\mu^d = C_d$ whenever $F_\mu^d \neq 0$, irrespective of the detailed distribution of $\bm\tau$. This observation provides the basis for identifying the geometric constraint governing the force partition for ellipsoidal bodies.

\section{From the spherical one-half law to the ellipsoidal identity}
\label{s3}

The force identities established in the preceding section show that the relation between the viscous-pressure and viscous-stress forces is governed by the auxiliary potential on the body surface, rather than by the detailed flow field itself. For a sphere, the isotropy of the geometry imposes a universal proportionality of $1/2$ in every direction. For a non-spherical body, however, different directions are geometrically inequivalent, and the corresponding force ratio, if it remains independent of the flow, must reflect this anisotropy. We first investigate this question for spheroids in uniform flow along their axis of symmetry, where the force partition can be examined independently of transverse contributions. The resulting numerical evidence reveals a geometry-dependent ratio that coincides with the inviscid added-mass coefficient. We then establish this connection analytically for general triaxial ellipsoids and examine its validity under more general flow conditions and body orientations.

\subsection{Numerical discovery in spheroids}
\label{s3.1}

We begin with a spheroid immersed in a uniform flow along its axis of symmetry, $\bm U_0=U_0\bm e_x$. With $b=c$, its geometry is characterized by the aspect ratio $\chi=b/a$, where $\chi>1$ and $\chi<1$ correspond to oblate and prolate spheroids, respectively. The flow is computed in an axisymmetric configuration until steady state, and the resulting drag contributions are extracted along $\bm e_x$. We vary the Reynolds number over $1\leq Re\leq800$ and consider three viscosity ratios, $\mu^*=0.01$, $1$ and $100$, representing bubbles, drops and nearly rigid particles, respectively \citep{zhang2025lift,long2026spherical}. For oblate spheroids, $\chi$ ranges from $1.2$ to $2.4$ in increments of $0.4$, while the counterpart values of $1/\chi$ are considered for prolate spheroids.

\begin{figure}
    \centerline{\includegraphics[width=1.0\textwidth]{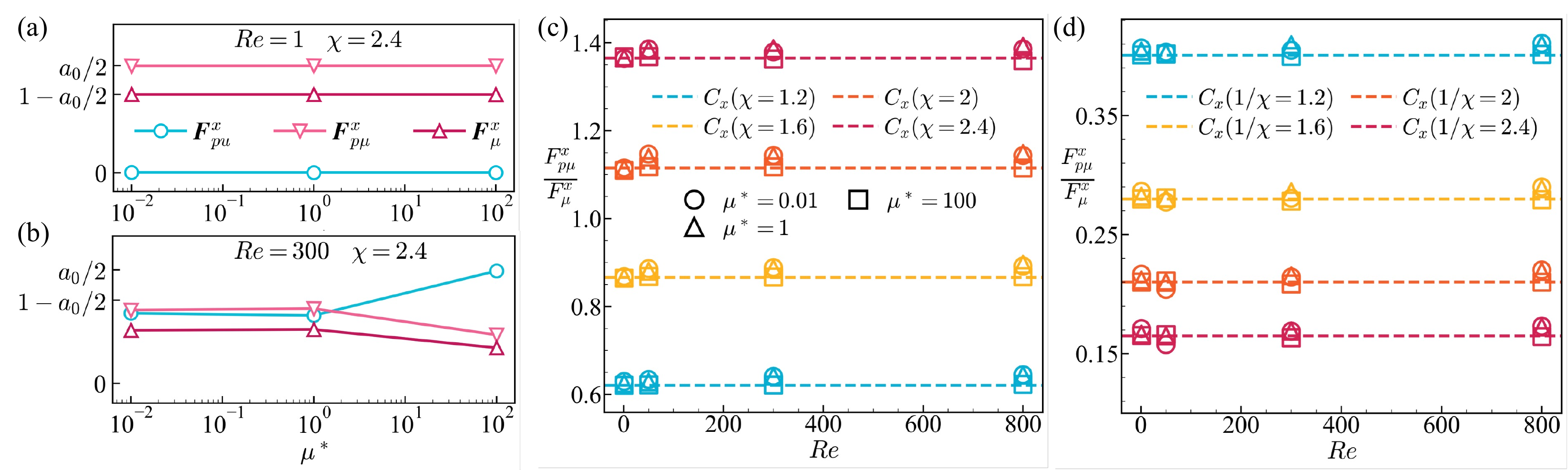}}
    \caption{Drag decomposition and viscous-force ratio for spheroids in axial uniform flow. (a,b) Inertial-pressure, viscous-pressure and viscous-stress contributions, normalized by the total drag, for an oblate spheroid with $\chi=2.4$ at $Re=1$ and $300$, respectively, over the considered viscosity ratios. (c,d) Ratio of viscous-pressure to viscous-stress drag over the $(\chi,Re,\mu^*)$ parameter range for oblate and prolate spheroids, respectively.}
    \label{f2_uniform}
\end{figure}

We first examine how the individual drag contributions evolve with $Re$. Figures~\ref{f2_uniform}(a) and (b) show the inertial-pressure, viscous-pressure and viscous-stress contributions, $F_{pu}^x$, $F_{p\mu}^x$ and $F_\mu^x$, normalized by the total drag $F^x$, for an oblate spheroid with $\chi=2.4$ at $Re=1$ and $300$, respectively. At low $Re$, the inertial-pressure contribution is negligible, and the normalized viscous-pressure contribution is independent of $\mu^*$. For a rigid spheroid, this contribution was obtained by \citet{aoi1955steady} and subsequently recognized by \citet{ouchene2024orientation} as one half of the shape factor $a_0$, defined as
\begin{equation}
    a_0=
    \begin{cases}
    2(\alpha_0^2+1)(1-\alpha_0\cot^{-1}\alpha_0),
    & \chi>1 \quad \text{(oblate)},\\[2pt]
    2(\alpha_0^2-1)(\alpha_0\coth^{-1}\alpha_0-1),
    & \chi<1 \quad \text{(prolate)},
    \end{cases}
    \label{e3.1_shape_factor}
\end{equation}
where $\alpha_0=1/\sqrt{\chi^2-1}$ for oblate spheroids and $\alpha_0=1/\sqrt{1-\chi^2}$ for prolate spheroids. Our numerical results recover $F_{p\mu}^x/F^x=a_0/2$ in the nearly rigid-particle limit, and further show that the same normalized viscous-pressure contribution can also be obtained for drops and bubbles. At $Re=300$, however, the inertial-pressure contribution becomes comparable to the viscous-pressure contribution for bubbles and drops, and even dominates it for nearly rigid particles. This explains why the total pressure-to-viscous-stress ratio becomes sensitive to $Re$, as also reported by \citet{masliyah1970numerical}. The total pressure force mixes two physically distinct contributions, and therefore does not expose the underlying geometric relation.

A different picture emerges when the pressure force is separated into its inertial and viscous parts. As shown in figures~\ref{f2_uniform}(c) and (d), the ratio $F_{p\mu}^x/F_\mu^x$ collapses onto a single value for each aspect ratio, irrespective of $Re$ and $\mu^*$. The same behaviour is observed for both oblate and prolate spheroids. Thus, despite substantial changes in the relative magnitudes of the individual force contributions, their viscous-pressure to viscous-stress ratio remains determined solely by the spheroidal geometry.

The value of this geometric ratio can be identified from the classical creeping-flow solution. In this limit, the inertial-pressure contribution vanishes, so that $F_p^x=F_{p\mu}^x$ and $F^x=F_{p\mu}^x+F_\mu^x$. For a rigid spheroid, the result of \citet{aoi1955steady} gives $F_{p\mu}^x/F^x=a_0/2$. Consequently,
\begin{equation}
\frac{F_{p\mu}^x}{F_\mu^x}
=
\frac{F_{p\mu}^x/F^x}{1-F_{p\mu}^x/F^x}
=
\frac{a_0/2}{1-a_0/2}
=
\frac{a_0}{2-a_0}
\equiv C_x.
\label{e3.2_creeping_force_ratio}
\end{equation}
The last expression is precisely the classical added-mass coefficient of a spheroid translating along its axis of symmetry \citep{lamb1932hydrodynamics,zhang2019vortex}. Hence, the numerical collapse observed over the entire range of Reynolds numbers and viscosity ratios is not merely a geometry-dependent regularity: its value is exactly the corresponding inviscid added-mass coefficient. In the spherical limit, $\chi\to1$, one recovers $a_0=2/3$ and therefore $C_x=1/2$, recovering the one-half law established in our previous work \citep{long2026spherical}.

This correspondence raises a more fundamental question: is it specific to spheroids translating along their symmetry axis, or does it reflect a general property of ellipsoidal geometry? The axisymmetric calculations above cannot address the two transverse directions, nor can they establish whether the same relation survives when all three principal axes are distinct. We address these questions next by considering the auxiliary potential for a general triaxial ellipsoid. For completeness, the explicit derivation using oblate spheroidal coordinates is provided in Appendix~\ref{appB}.

\subsection{Extension to triaxial ellipsoids}
\label{s3.2}

The preceding results establish the geometric force relation along the symmetry axis of a spheroid. A natural question is whether it also holds in the transverse directions, where the geometry and the corresponding added-mass coefficients differ. In creeping flow, \citet{ouchene2024orientation} proposed an analogous relation for the transverse force on rigid spheroids and supported it numerically. Whether this relation persists at finite Reynolds numbers and for arbitrary viscosity ratios, however, remains unknown. More generally, the axial results for spheroids suggest that the same geometric relation may hold independently along all three principal directions of a triaxial ellipsoid. We now establish this result analytically using the classical potential-flow solution for a general ellipsoid.

Consider a triaxial ellipsoid with semi-axes $a$, $b$ and $c$ aligned with the Cartesian directions $x$, $y$ and $z$, respectively. We first consider the auxiliary potential $\phi_x$ associated with unit translation along $-\bm e_x$. Following \citet{lamb1932hydrodynamics}, its solution in the exterior domain can be expressed as
\begin{equation}
    \phi_x(\bm x)
    =
    \frac{abc}{2-a_0}\,x
    \int_{\lambda(\bm x)}^\infty
    \frac{ds}{(a^2+s)\delta(s)},
    \label{e3.17_ellipsoid_potential}
\end{equation}
where
\begin{equation}
    \delta(s)=\sqrt{(a^2+s)(b^2+s)(c^2+s)},
    \qquad
    a_0=abc\int_0^\infty
    \frac{ds}{(a^2+s)\delta(s)}.
\end{equation}
The confocal coordinate $\lambda(\bm x)$ is determined implicitly by
\begin{equation}
    \frac{x^2}{a^2+\lambda}
    +\frac{y^2}{b^2+\lambda}
    +\frac{z^2}{c^2+\lambda}=1.
\end{equation}
On the ellipsoidal surface $(\mathcal S)$, $\lambda=0$, and the potential therefore reduces to
\begin{equation}
    \phi_x\big|_{(\mathcal S)}
    =C_x x,
    \qquad
    C_x=\frac{a_0}{2-a_0}.
    \label{e3.18_ellipsoid_potential}
\end{equation}
Here, $C_x$ is precisely the dimensionless added-mass coefficient for translation along the $x$-axis \citep{lamb1932hydrodynamics}. Thus, the auxiliary potential varies linearly with the corresponding coordinate over the entire ellipsoidal surface. Its tangential gradient is consequently
\begin{equation}
    \nabla_s\phi_x\big|_{(\mathcal S)}
    =C_x\nabla_s x
    =C_x\left[
    \bm e_x-(\bm e_x\cdot\bm n)\bm n
    \right].
    \label{eq3.19_tangential_gradient}
\end{equation}

This surface relation directly determines the viscous-force partition. Substituting equation~\eqref{eq3.19_tangential_gradient} into the force identities established in section~\ref{s2.2}, we obtain
\begin{equation}
\begin{aligned}
    F_{p\mu}^x
    &=
    \int_{(\mathcal S)}
    \bm\tau\cdot\nabla_s\phi_x\,dS\\
    &=
    C_x\int_{(\mathcal S)}
    \bm\tau\cdot\nabla_s x\,dS
    =
    C_x F_\mu^x.
\end{aligned}
\label{e3.20_ellipsoid_force}
\end{equation}
The same derivation applies by cyclic permutation to translations along the $y$- and $z$-axes. Specifically, introducing
\begin{equation}
\begin{aligned}
    b_0&=abc\int_0^\infty
    \frac{ds}{(b^2+s)\delta(s)}, \qquad
    c_0=abc\int_0^\infty
    \frac{ds}{(c^2+s)\delta(s)},
\end{aligned}
\end{equation}
the corresponding added-mass coefficients are
\begin{equation}
    C_y=\frac{b_0}{2-b_0},
    \qquad
    C_z=\frac{c_0}{2-c_0},
\end{equation}
and the three force components satisfy
\begin{equation}
    F_{p\mu}^x=C_xF_\mu^x,\qquad
    F_{p\mu}^y=C_yF_\mu^y,\qquad
    F_{p\mu}^z=C_zF_\mu^z.
    \label{e3.21_ellipsoid_identity}
\end{equation}
Thus, in the principal-axis frame, the three relations can be combined into
\begin{equation}
    \bm F_{p\mu}=\mathbb{C}_A^{(xyz)}\cdot\bm F_\mu,
    \qquad
    \mathbb{C}_A^{(xyz)}=
    \begin{pmatrix}
        C_x&0&0\\
        0&C_y&0\\
        0&0&C_z
    \end{pmatrix},
    \label{e3.23_ellipsoid_tensor_identity}
\end{equation}
where $\mathbb{C}_A^{(xyz)}$ is precisely the added-mass coefficient tensor of the ellipsoid in the fixed Cartesian framework \citep{korotkin2008added,magnaudet2000motion}. This identity establishes that the viscous-pressure force is obtained by applying the purely geometric added-mass tensor to the viscous-stress force, irrespective of the flow conditions. Since the derivation imposes no restriction on the interfacial shear stress $\bm\tau$, the resulting force relation is independent of the Reynolds number, viscosity ratio, flow inhomogeneity and unsteadiness. 
The previously established one-half law for spherical bodies (Long et al. 2026) follows immediately as the isotropic limit of equation~\eqref{e3.23_ellipsoid_tensor_identity}. For a sphere, $C_x=C_y=C_z=1/2$, such that $\mathbb{C}_A=\mathbb{I}/2$ and hence $\bm F_{p\mu}=\bm F_\mu/2$.
Thus, the spherical one-half law is a special case of the general tensorial identity for ellipsoids. 

We next test the predicted relation under flow conditions that go beyond the axisymmetric uniform-flow configuration considered above. We first consider an oblate spheroid in linear shear flow, for which the undisturbed velocity is $\bm U_0=(U_0+my)\bm e_x$ \citep{legendre1998lift,zhang2025lift}, with $m$ denoting the imposed shear rate. The dimensionless shear rate is fixed at $Sr=2mR/U_0=0.2$, where $R$ is the radius of an equal-volume sphere. Unlike the preceding uniform-flow configuration, the present flow is three-dimensional and produces both streamwise drag and transverse lift. It therefore provides a direct test of the predicted force relation in two distinct principal directions. For the transverse direction, the corresponding added-mass coefficient is
\begin{equation}
    C_y=\frac{b_0}{2-b_0},
    \qquad
    b_0=(1+\alpha_0^2)\alpha_0\cot^{-1}\alpha_0-\alpha_0^2,
    \qquad
    \alpha_0=\frac{1}{\sqrt{\chi^2-1}}.
    \label{e3.23_transverse_added_mass}
\end{equation}

\begin{figure}
    \centerline{\includegraphics[width=1.0\textwidth]{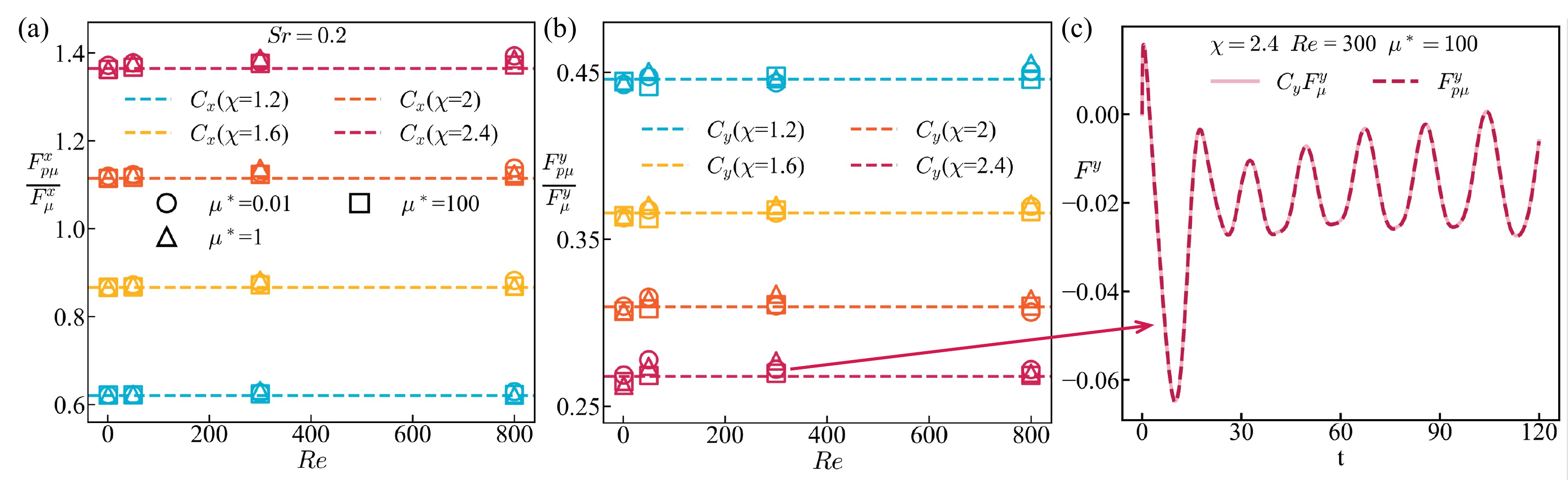}}
    \caption{Viscous-force ratios for an oblate spheroid in linear shear flow. (a) Ratio of viscous-pressure to viscous-stress drag over the $(\chi,Re,\mu^*)$ parameter range at $Sr=0.2$, compared with the corresponding added-mass coefficient $C_x$. (b) Corresponding ratio for the transverse lift, compared with $C_y$. (c) Time histories of the viscous-pressure and viscous-stress lift components for $(\chi,Re,\mu^*)=(2.4,300,100)$.}
    \label{f3_shear}
\end{figure}

The numerical results are presented in figures~\ref{f3_shear}(a) and (b). Over the full ranges of aspect ratios, Reynolds numbers and viscosity ratios considered, both the drag and lift ratios agree closely with their respective added-mass coefficients. The relation therefore extends beyond the axial direction and remains valid for the transverse force, including at finite Reynolds numbers and for different interfacial conditions. For highly viscous drops, vortex shedding can introduce substantial temporal fluctuations in the force components. In these cases, the ratios in figures~\ref{f3_shear}(a) and (b) are evaluated using time-averaged forces. Figure~\ref{f3_shear}(c), for the representative case $(\chi,Re,\mu^*)=(2.4,300,100)$, further shows that the instantaneous viscous-pressure and viscous-stress lift components retain the predicted proportionality throughout the unsteady evolution.

\begin{figure}
    \centerline{\includegraphics[width=1.0\textwidth]{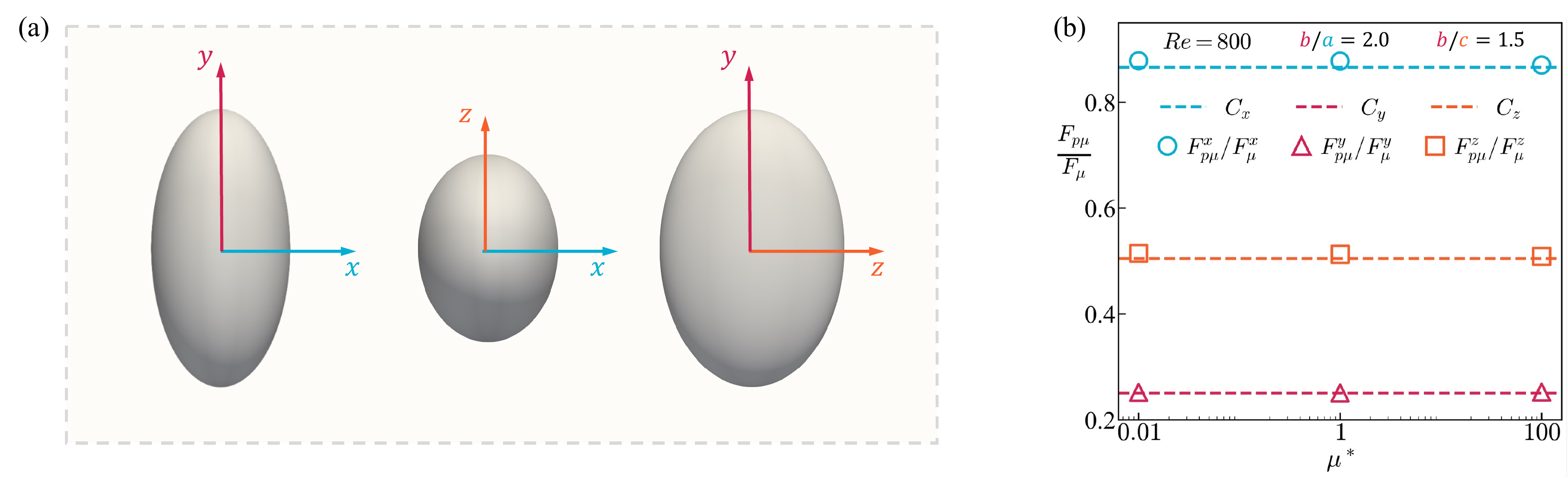}}
    \caption{Viscous-force ratios for a triaxial ellipsoid in Arnold--Beltrami--Childress flow. (a) Three orthogonal views of the ellipsoid with $b/a=2.0$ and $b/c=1.5$. (b) Ratios of the viscous-pressure to viscous-stress force components along the three principal directions for different viscosity ratios at $Re=800$, compared with the corresponding added-mass coefficients.}
    \label{f4_ellipsoid}
\end{figure}

We finally consider a genuinely triaxial ellipsoid, for which all three principal directions are geometrically distinct. As illustrated in figure~\ref{f4_ellipsoid}(a), the semi-axes are chosen such that $b/a=2.0$ and $b/c=1.5$. The ellipsoid is immersed in a fully three-dimensional Arnold--Beltrami--Childress (ABC) flow \citep{dombre1986chaotic}, whose undisturbed velocity field is
\begin{equation}
\begin{aligned}
    u_x&=A\sin(kz)+C\cos(ky),\\
    u_y&=B\sin(kx)+A\cos(kz),\\
    u_z&=C\sin(ky)+B\cos(kx),
\end{aligned}
\end{equation}
where $A=B=C=U_0$ and $k=4\pi/L$, with $L$ denoting the domain size. We fix $Re=800$ and vary the viscosity ratio over $0.01\leq\mu^*\leq100$. For this geometry, the classical added-mass coefficients are $C_x=0.87$, $C_y=0.25$ and $C_z=0.50$ \citep{lamb1932hydrodynamics}.

As shown in figure~\ref{f4_ellipsoid}(b), the three force ratios agree closely with their respective added-mass coefficients over the entire viscosity-ratio range. This agreement holds simultaneously along all three principal directions, despite the absence of axisymmetry and the strongly three-dimensional, spatially varying background flow. Together with the shear-flow results, these tests confirm that the geometric identity established above is not restricted to axial translation or spheroidal geometry, but extends to general triaxial ellipsoids and arbitrary principal directions.

\subsection{Tensorial identity for arbitrarily oriented ellipsoids}
\label{s3.3}

The preceding analysis establishes the equivalence between the viscous-force ratio and the added-mass coefficient along each principal axis of an ellipsoid. A natural question is whether this relation remains valid when the direction of interest is not aligned with a principal axis. In this case, the force components along different directions become coupled, and the scalar relation established above must be generalized to a tensorial form.

Consider an arbitrarily oriented ellipsoid with principal axes $(\bm e_a,\bm e_b,\bm e_c)$. In its principal-axis frame, the viscous-force relation established in section~\ref{s3.2} can be written as
\begin{equation}
    \bm F_{p\mu}^{(abc)}
    =
    \mathbb{C}_A^{(abc)}\cdot\bm F_\mu^{(abc)},
    \qquad
    \mathbb{C}_A^{(abc)}=
    \begin{pmatrix}
        C_a&0&0\\
        0&C_b&0\\
        0&0&C_c
    \end{pmatrix},
    \label{e3.28_principal}
\end{equation}
where $C_a$, $C_b$ and $C_c$ are the corresponding added-mass coefficients. Let $\mathbb Q$ denote the rotation tensor transforming vectors from the principal-axis frame to a fixed Cartesian frame $(\bm e_x,\bm e_y,\bm e_z)$. Since both force vectors transform according to the same rotation, we have
$\bm F_\mu^{(xyz)}=\mathbb Q\cdot\bm F_\mu^{(abc)}$
and
$\bm F_{p\mu}^{(xyz)}=\mathbb Q\cdot\bm F_{p\mu}^{(abc)}$.
Using the orthogonality of $\mathbb Q$, equation~\eqref{e3.28_principal} therefore becomes
\begin{equation}
    \bm F_{p\mu}^{(xyz)}
    =
    \mathbb C_A^{(xyz)}\cdot\bm F_\mu^{(xyz)},
    \qquad
    \mathbb C_A^{(xyz)}=\mathbb Q\cdot\mathbb{C}_A^{(abc)}\cdot\mathbb Q^T.
    \label{e3.31_tensor}
\end{equation}
Thus, the scalar relations along the principal axes are simply the diagonal representation of a more general tensorial identity. Importantly, the identity itself remains exact for an arbitrarily oriented ellipsoid, although the force components in a fixed Cartesian frame are no longer independent.

\begin{figure}
    \centerline{\includegraphics[width=1.0\textwidth]{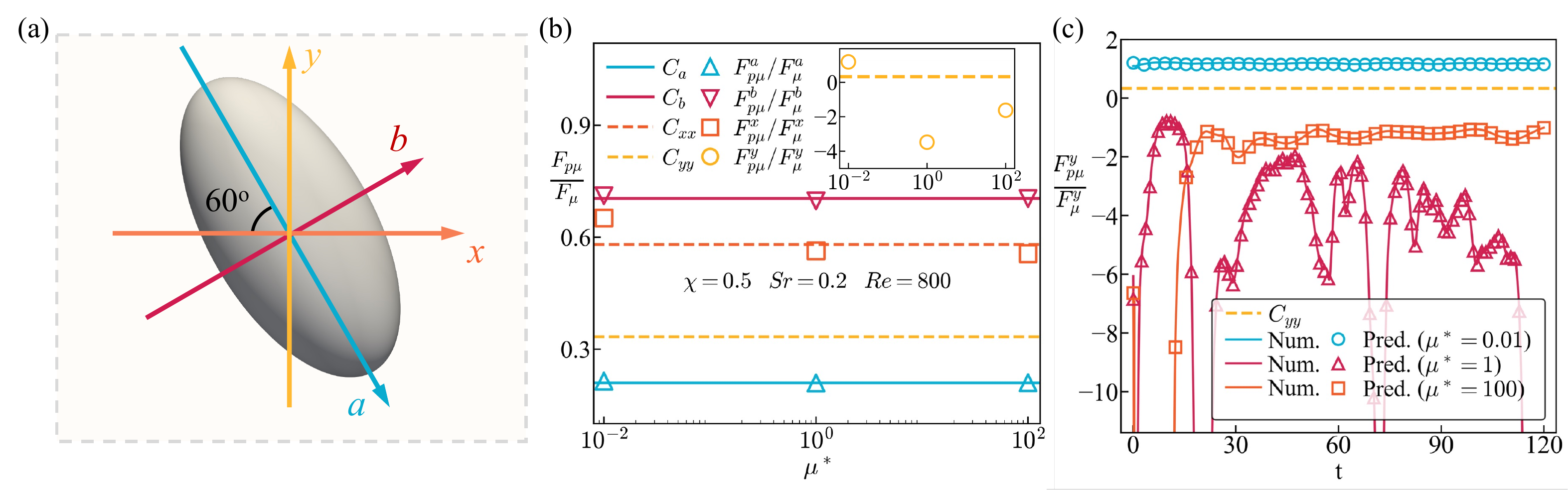}}
    \caption{Viscous-force ratios for an inclined prolate spheroid in linear shear flow. (a) Schematic of the spheroid with $\chi=b/a=0.5$ inclined at $\theta_a=60^\circ$ to the incoming flow. (b) Ratios of the viscous-pressure force to the viscous-stress force along the fixed Cartesian directions $x$ and $y$ and the principal axes $a$ and $b$, for different viscosity ratios at $Sr=0.2$ and $Re=800$. (c) Comparison of the numerical $y$-direction force ratio with the prediction of equation~\eqref{e3.33_ratio_xy}.}
    \label{f5_inclined}
\end{figure}

To illustrate the consequences, we consider a prolate spheroidal droplet whose symmetry axis $a$ is inclined at an angle $\theta_a$ to the incoming flow along $\bm e_x$, as illustrated in figure~\ref{f5_inclined}(a). The spheroid is rotated clockwise about the $z$-axis, with $\chi=b/a=0.5$. Owing to the linearity of potential flow, the auxiliary potential associated with translation along $\bm e_x$ can be constructed from the solutions along the two principal axes in the $xOy$ plane. On the interface, it takes the form
\begin{equation}
\begin{aligned}
    \phi_x\big|_{(\mathcal S)}
    &=
    \left(C_a\cos^2\theta_a+C_b\sin^2\theta_a\right)x \quad+ \left(C_b-C_a\right) \sin\theta_a\cos\theta_a\,y\\
    &=C_{xx} x+C_{xy}y,
\end{aligned}
\label{e3.32_inclined_potential}
\end{equation}
where $C_{xx}=C_a\cos^2\theta_a+C_b\sin^2\theta_a$ and $C_{xy}=(C_b-C_a)\sin\theta_a\cos\theta_a$. The former is the diagonal added-mass coefficient in the $x$ direction, whereas the latter is the off-diagonal coefficient associated with the cross-directional inertial response. Consequently, the viscous-force ratio along $\bm e_x$ is no longer determined solely by $C_{xx}$.
More generally, for this configuration, the added-mass coefficient tensor is
\begin{equation}
    \mathbb C_A^{(xyz)}=
    \begin{pmatrix}
        C_{xx}&C_{xy}&0\\
        C_{xy}&C_{yy}&0\\
        0&0&C_c
    \end{pmatrix},
\end{equation}
where $C_{yy}=C_a\sin^2\theta_a+C_b\cos^2\theta_a$. Substitution into equation~\eqref{e3.31_tensor} gives the viscous-force ratios along the fixed Cartesian directions:
\begin{equation}
    \frac{F_{p\mu}^x}{F_\mu^x}
    =
    C_{xx}+C_{xy}\frac{F_\mu^y}{F_\mu^x},
    \qquad
    \frac{F_{p\mu}^y}{F_\mu^y}
    =
    C_{yy}+C_{xy}\frac{F_\mu^x}{F_\mu^y}.
    \label{e3.33_ratio_xy}
\end{equation}
These expressions reveal an important distinction. Although the added-mass tensor is determined solely by the geometry and orientation, the componentwise viscous-force ratios away from the principal directions also depend on the relative magnitudes of the viscous-stress force components. They are therefore generally flow-dependent and may vary with time in unsteady flows. In contrast, along the principal axes, the off-diagonal coefficients vanish and the original scalar relations are recovered exactly.

We test this prediction by placing the inclined prolate spheroid in a linear shear flow with $Sr=0.2$ and $Re=800$, while varying the viscosity ratio. The viscous-force ratios are evaluated along the fixed Cartesian directions $\bm e_x$ and $\bm e_y$, as well as along the principal axes $\bm e_a$ and $\bm e_b$. The results are shown in figure~\ref{f5_inclined}(b). As expected, the ratios along the two principal axes remain in good agreement with their respective added-mass coefficients, irrespective of the inclination angle. In contrast, the ratios along the fixed Cartesian directions generally differ from the corresponding diagonal entries of $\mathbb C_A$. The departure is particularly pronounced in the $y$ direction, whereas the $x$-direction ratio remains comparatively close to $C_{xx}$, with deviations ranging from approximately $3.09\%$ at $\mu^*=1$ to $11.2\%$ for the bubble case at $\mu^*=0.01$.

The origin of this difference is directly apparent from equation~\eqref{e3.33_ratio_xy}. In the present flow, the viscous-stress lift is much smaller than the drag. Hence, the cross-directional correction $C_{xy}F_\mu^y/F_\mu^x$ in the $x$-direction ratio remains relatively small, whereas the corresponding correction $C_{xy}F_\mu^x/F_\mu^y$ in the $y$ direction can become substantial. Figure~\ref{f5_inclined}(c) confirms this interpretation: the $y$-direction viscous-force ratio predicted by equation~\eqref{e3.33_ratio_xy} agrees closely with the direct numerical results.

These results demonstrate that the apparent departure from the scalar added-mass relation along non-principal directions does not represent a breakdown of the geometric identity. Rather, it reflects the coupling between force components induced by the orientation of the ellipsoid. The exact relation is tensorial, with the added-mass coefficient tensor providing the geometric mapping between the viscous-pressure and viscous-stress forces. The familiar scalar relation is recovered whenever the force is evaluated along a principal axis.

\section{Physical origin and scope of the viscous--inviscid equivalence}
\label{s4}

\subsection{Why does added mass appear?}
\label{s4.1}

The preceding analysis establishes an exact equivalence between the viscous-force ratio and the inviscid added-mass coefficient. Although these quantities arise from fundamentally different physical processes, their connection can be understood by examining how each measures the relation between rigid-body translation and the associated potential flow. We first consider the viscous-force ratio from the viewpoint of virtual power. The auxiliary potential flow introduced in the force-element analysis of \citet{chang1992potential} can be interpreted as the flow induced by assigning the body a unit virtual translational velocity along $-\bm e_d$. Recalling the force identities established in section \ref{s2.2}, the two viscous-force components can be expressed as
\begin{equation}
\begin{aligned}
F_\mu^d
&=\int_{(\mathcal S)}\bm\tau\cdot\bm e_d\,dS
=\int_{(\mathcal S)}\bm\tau\cdot\nabla_s x_d\,dS,\\
F_{p\mu}^d
&=\int_{(\mathcal S)}\bm\tau\cdot\nabla\phi_d\,dS
=\int_{(\mathcal S)}\bm\tau\cdot\nabla_s\phi_d\,dS,
\end{aligned}
\label{e4.1_virtual_power}
\end{equation}
where the second equalities follow from the tangential nature of $\bm\tau$. Since these surface integrals pair a stress with a virtual velocity field, they admit a virtual-power interpretation. These expressions reveal the physical distinction between the two viscous-force contributions: both can be interpreted in terms of the virtual power of the same effective boundary shear stress, but with two different velocity fields. The viscous-stress force corresponds to rigid-body translation, whereas the viscous-pressure force corresponds to the induced potential flow. As $\bm\tau$ is tangential, only the tangential components of these velocity fields contribute to the virtual power. This interpretation is closely related to the virtual-power viewpoint discussed by \citet{yu2014virtual}.

The added-mass coefficient provides another measure of the relation between these two motions, but through fluid inertia rather than viscous power. Consider the same potential flow induced by a unit translation of the body. Its kinetic energy in the exterior fluid is
\begin{equation}
\begin{aligned}
\mathcal{K}^e
&=\frac{1}{2}\rho^e
\int_{\Omega_e}|\nabla\phi_d|^2\,d\Omega
=\frac{1}{2}\rho^e
\int_{(\mathcal S)}\phi_d\,\bm e_d\cdot\bm n\,dS,\\
\mathcal{K}_0
&=\frac{1}{2}\rho^e V
=\frac{1}{2}\rho^e
\int_{(\mathcal S)}x_d\,\bm e_d\cdot\bm n\,dS,
\end{aligned}
\label{e4.2_added_mass_energy}
\end{equation}
where the first equality for $\mathcal{K}^e$ follows from Green's identity and the boundary condition for the auxiliary potential, while $\mathcal{K}_0$ is the kinetic energy of an equal-volume fluid parcel undergoing uniform translation at the same velocity. The added-mass coefficient is therefore
\begin{equation}
C_{AM,d}
=\frac{\mathcal{K}^e}{\mathcal{K}_0}
=\frac{\displaystyle\int_{(\mathcal S)}
\phi_d\,\bm e_d\cdot\bm n\,dS}
{\displaystyle\int_{(\mathcal S)}
x_d\,\bm e_d\cdot\bm n\,dS}.
\label{e4.3_added_mass_definition}
\end{equation}
Equivalently, this coefficient measures the ratio of the acceleration-induced pressure force associated with the exterior potential flow to the inertial force required to accelerate an equal-volume fluid parcel, as discussed by \citet{graham2019decomposition}.

Both quantities thus compare rigid-body translation with the translation-induced potential flow, but through different physical measures: the viscous-force ratio through the virtual power of the interfacial shear stress, and the added-mass coefficient through the kinetic energy of the induced potential flow. The key is that, for translation along a principal axis of an ellipsoid, the auxiliary potential on the interface satisfies the exact linear relation $\phi_d|_{(\mathcal S)}=C_d x_d+K$, where $K$ is an arbitrary constant and $C_d$ is the corresponding added-mass coefficient. Consequently, $\nabla_s\phi_d=C_d\nabla_s x_d$, and substitution into equation~\eqref{e4.1_virtual_power} immediately gives
\begin{equation}
\frac{F_{p\mu}^d}{F_\mu^d}
=
\frac{\displaystyle\int_{(\mathcal S)}
\bm\tau\cdot\nabla_s\phi_d\,dS}
{\displaystyle\int_{(\mathcal S)}
\bm\tau\cdot\nabla_s x_d\,dS}
=C_d=C_{AM,d}.
\label{e4.4_physical_equivalence}
\end{equation}
The equality is therefore not a dynamical equivalence between viscosity and inertia; it is a geometric equivalence created by the linear surface potential of an ellipsoid.

\subsection{Scope and limits of the identity}
\label{s4.2}

The above interpretation also identifies the geometric condition underlying the viscous--inviscid equivalence. For a given direction $\bm e_d$, a sufficient condition for a geometry-only force decomposition is that the auxiliary potential satisfy
\begin{equation}
\nabla_s\phi_d=C_d\nabla_s x_d,
\qquad\text{or equivalently}\qquad
\phi_d=C_d x_d+K
\quad\text{on}\ (\mathcal S),
\label{e4.5_geometric_criterion}
\end{equation}
where the equivalence between the two forms follows for a connected interface. Under this condition, the proportionality factor is independent of the distribution of the interfacial shear stress and therefore of the flow and interfacial conditions. The corresponding coefficient is precisely the added-mass coefficient defined by equation~\eqref{e4.3_added_mass_definition}. Ellipsoids satisfy this condition exactly along their principal directions, which explains the generality of the identity established in the present work. The criterion itself, however, is not restricted to ellipsoids: any geometry satisfying the same whole-surface potential relation would exhibit the corresponding force partition. For generic non-ellipsoidal bodies, this condition is not generally satisfied. The resulting departure from the geometric identity is illustrated by the composite-spheroid calculations in Appendix~\ref{appC}.

To examine how the identity is modified beyond the ellipsoidal class, we further consider a composite spheroid formed by joining two spheroidal halves with different aspect ratios but a common transverse semi-axis. The auxiliary potential approximately follows the linear surface distributions of the two corresponding perfect spheroids over the front and rear portions, respectively, but must adjust between these two branches within a transition region near their junction. The resulting potential is therefore only piecewise linear, rather than satisfying a single linear relation over the entire interface, and the exact geometric identity is no longer enforced. Nevertheless, the added-mass coefficient remains well approximated by a geometrically weighted average of those of the two constituent spheroids. In contrast, the corresponding viscous-force ratio is weighted by the integrated boundary shear stresses over the two portions and consequently depends on the flow conditions. Partial cancellation between these contributions, particularly for the lift, can further amplify the departure from the approximate prediction. Detailed calculations, the corresponding weighted models, and their numerical validation are provided in Appendix~\ref{appC}.

\section{Conclusion}
\label{s5}

The present study establishes an exact geometric identity governing the decomposition of viscous forces on an ellipsoidal body in unbounded incompressible flow. Along each principal axis, the viscous-pressure force is proportional to the viscous-stress force, with the proportionality coefficient given exactly by the corresponding inviscid added-mass coefficient. This relation is independent of the Reynolds number, viscosity ratio, flow inhomogeneity, and unsteadiness. It recovers the one-half law previously established for spherical bodies \citep{long2026spherical}, as well as the corresponding results for spheroidal bodies in creeping flow \citep{aoi1955steady,ouchene2024orientation}, as special cases of a single geometric law. Furthermore, for an arbitrarily oriented ellipsoid, the relation takes a compact tensorial form involving the added-mass coefficient tensor, thereby extending the scalar identities along the principal axes to general directions.

The underlying mechanism is the linear distribution of the auxiliary potential on an ellipsoidal surface. Although the viscous-force ratio and the added-mass coefficient originate from viscous and inviscid dynamics, respectively, both characterize the relation between rigid-body translation and the associated potential flow, through virtual power and fluid kinetic energy. The linear surface potential makes these two otherwise distinct measures mathematically equivalent, fixing the partition of the resultant viscous force solely through geometry. This also identifies the scope of the identity: for general non-ellipsoidal bodies, the corresponding surface potential is not necessarily linear, and the viscous-force ratio can consequently depend on the flow-dependent distribution of interfacial shear stress. The analysis of composite spheroids further illustrates how departures from the exact geometric relation arise when the global linearity of the surface potential is lost.

Beyond establishing this geometric identity, the present results provide a direct means of determining the viscous-pressure contribution from the viscous-stress force and the added-mass coefficient, without requiring a separate evaluation of the viscous-pressure field. This offers a useful constraint for hydrodynamic force decomposition and a stringent benchmark for numerical methods, particularly in flows where the individual force contributions are difficult to resolve accurately. More broadly, the connection established here between viscous-force partitioning and inviscid added mass demonstrates how a geometric property of the potential flow can impose an exact constraint on the global mechanical response of a body, despite substantial changes in the surrounding flow dynamics.

\begin{bmhead}[Acknowledgements]
The authors gratefully acknowledge the support of the NSFC under grant numbers W2511004, 12588201, and that of the National Key R$\&$D Program of China under grant number 2023YFA1011000.
\end{bmhead}

\begin{bmhead}[Declaration of interests]
The authors report no conflict of interest.
\end{bmhead}

%
%
%
%
%
%

\appendix
\begin{appen}

\section{Numerical details and validation}
\label{appA}

The numerical simulations are performed using a solver developed in our group for flows past viscous droplets of arbitrary shape and viscosity ratio \citep{wei2025sharp}, implemented within the open-source \textit{Basilisk} framework \citep{popinet2015quadtree}. The solver employs a Cartesian-grid formulation with an embedded-boundary treatment of the interface, allowing the internal and external flows to be solved simultaneously while imposing the interfacial conditions sharply. Here, we summarize the numerical treatment of the curved interface and present the validation tests relevant to the present study. Further implementation details and additional numerical tests can be found in our previous studies \citep{wei2025sharp,zhang2025lift}.

\subsection{Numerical methodology}

We consider a non-deforming, non-rotating viscous droplet of prescribed shape translating in an unbounded flow. Simulations are performed in the droplet-fixed frame, in which the droplet remains stationary while the external flow passes around it and drives the internal motion. The two phases are coupled through the interfacial conditions given by equation~\eqref{e2.3}. With an impermeable interface and no Marangoni stress, these conditions reduce to continuity of tangential velocity and tangential viscous traction, together with zero normal velocity. In terms of the two orthogonal principal directions of the surface, denoted by $\bm t$ and $\bm s$, they read
\begin{eqnarray}
&&\bm{u}^e\cdot\bm{n}
=\bm{u}^i\cdot\bm{n}=0,
\label{e_a1}\\
&&\bm{u}^e\cdot\bm{t}
=\bm{u}^i\cdot\bm{t},
\qquad
\bm{u}^e\cdot\bm{s}
=\bm{u}^i\cdot\bm{s},
\label{e_a2}\\
&&\bm{t}\cdot(\mathbb{T}^e\cdot\bm{n})
=\bm{t}\cdot(\mathbb{T}^i\cdot\bm{n}),
\qquad
\bm{s}\cdot(\mathbb{T}^e\cdot\bm{n})
=\bm{s}\cdot(\mathbb{T}^i\cdot\bm{n}).
\label{e_a3}
\end{eqnarray}
The tangential stress conditions can be expressed in the local surface-fitted frame as \citep{wei2025sharp}
\begin{eqnarray}
\mu^e\left[
\frac{\partial u_t}{\partial n}
-\frac{u_t}{R_t}
\right]^e
&=&
\mu^i\left[
\frac{\partial u_t}{\partial n}
-\frac{u_t}{R_t}
\right]^i,
\nonumber\\
\mu^e\left[
\frac{\partial u_s}{\partial n}
-\frac{u_s}{R_s}
\right]^e
&=&
\mu^i\left[
\frac{\partial u_s}{\partial n}
-\frac{u_s}{R_s}
\right]^i,
\label{e_a4}
\end{eqnarray}
where $R_t$ and $R_s$ are the signed radii of curvature along the two principal directions, and $u_t$ and $u_s$ denote the corresponding tangential velocity components. The curvature terms are essential for accurately enforcing the tangential stress balance on a curved interface.

For a general smooth interface $(\mathcal S)$, the principal curvatures and directions are obtained from the Weingarten matrix \citep{kuhnel2015differential}. Locally parameterizing the interface as $\bm p=\bm p(\eta,\xi)$, its first and second fundamental forms are defined as
\begin{equation}
\begin{aligned}
\mathbb I_s &=
\begin{bmatrix}
\bm p_\eta\cdot\bm p_\eta &
\bm p_\eta\cdot\bm p_\xi\\
\bm p_\xi\cdot\bm p_\eta &
\bm p_\xi\cdot\bm p_\xi
\end{bmatrix},
\\
\mathbb{II}_s &=
\begin{bmatrix}
\bm p_{\eta\eta}\cdot\bm n &
\bm p_{\eta\xi}\cdot\bm n\\
\bm p_{\xi\eta}\cdot\bm n &
\bm p_{\xi\xi}\cdot\bm n
\end{bmatrix},
\end{aligned}
\end{equation}
where subscripts denote partial differentiation with respect to the surface coordinates. In the present method, the required surface derivatives are evaluated numerically using a height-function-based approach. The principal curvatures and directions are subsequently obtained from the eigenvalues and eigenvectors of the Weingarten matrix, $\mathbb W=\mathbb I_s^{-1}\mathbb{II}_s$.

To impose the interfacial conditions, the governing equations are solved in the fixed Cartesian frame $(\bm e_x,\bm e_y,\bm e_z)$, whereas the interfacial velocity is determined in the local surface-fitted frame $(\bm e_n,\bm e_t,\bm e_s)$. The latter is written as $\bm u^{\mathcal S}=(0,u_t^{\mathcal S},u_s^{\mathcal S})$, with the normal component vanishing according to equation~\eqref{e_a1}. The two tangential components are obtained independently by enforcing equations~\eqref{e_a2} and \eqref{e_a4} along the corresponding principal directions. Figure~\ref{f9}(a) illustrates the procedure for determining $u_t^{\mathcal S}$ in the local $(\bm e_n,\bm e_t)$ plane. From the surface centroid, the normal line is extended into both phases to intersect two interpolation lines on either side of the interface. The velocities at the surrounding Cartesian cell centres are projected onto $\bm t$ and interpolated to these intersection points. Denoting the distances of the two interpolation points from the interface by $d_1^e$ and $d_2^e$ in the external phase, and by $d_1^i$ and $d_2^i$ in the internal phase, with $d_1^k<d_2^k$ for $k=e,i$, and the corresponding interpolated tangential velocities by $u_{t1}^{e/i}$ and $u_{t2}^{e/i}$, the tangential stress balance is discretized as
\begin{align}
&\mu^e\left[
\frac{1}{d_2^e-d_1^e}
\left(
\frac{d_2^e}{d_1^e}(u_{t1}^e - u_t^{\mathcal S})
-
\frac{d_1^e}{d_2^e}(u_{t2}^e - u_t^{\mathcal S})
\right)
-\frac{u_t^{\mathcal S}}{R_t}
\right]
\nonumber\\
=&\mu^i\left[
\frac{1}{d_2^i-d_1^i}
\left(
\frac{d_2^i}{d_1^i}(u_t^{\mathcal S}-u_{t1}^i)
-
\frac{d_1^i}{d_2^i}(u_t^{\mathcal S}-u_{t2}^i)
\right)
-\frac{u_t^{\mathcal S}}{R_t}
\right].
\label{e_a6}
\end{align}
Solving this equation gives the interfacial tangential velocity $u_t^{\mathcal S}$. The same procedure in the $(\bm e_n,\bm e_s)$ plane determines $u_s^{\mathcal S}$. The resulting interfacial velocity is then transformed back to the Cartesian frame and imposed as an embedded-boundary condition in the Navier--Stokes solver. The viscous terms in the two phases are solved simultaneously using a fully implicit scheme, with the interfacial conditions enforced during the inner iterations. Further details of the discrete curvature evaluation, coordinate transformations, and sharp-interface implementation are given in \citet{wei2025sharp}.

\begin{figure}
    \centerline{\includegraphics[width=1.0\textwidth]{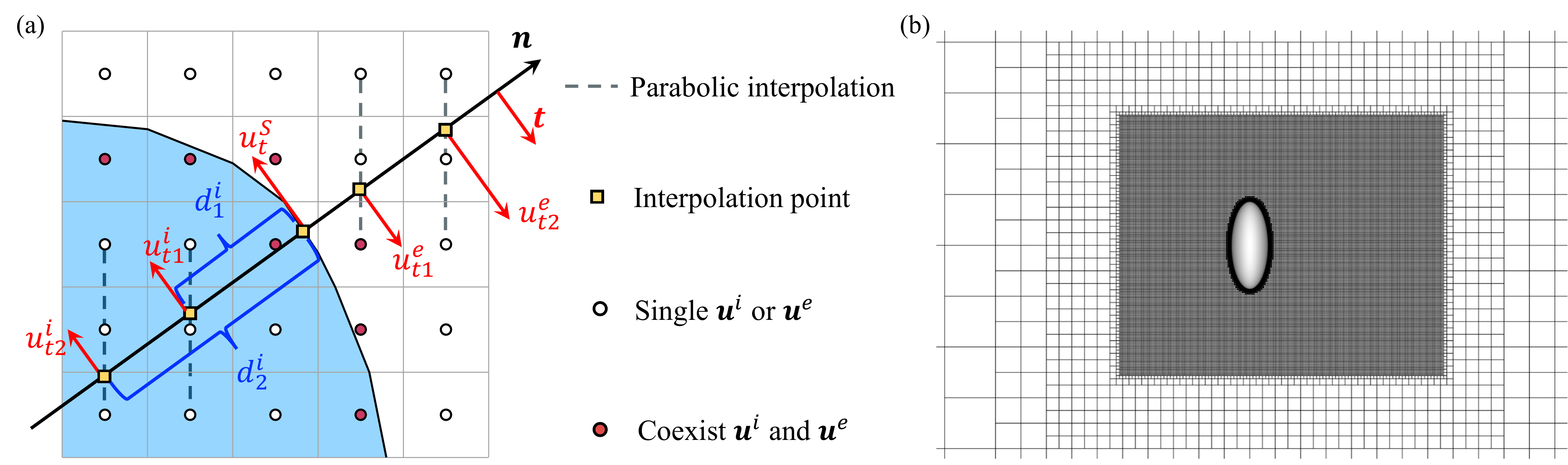}}
    \caption{(a) Schematic of the determination of the interfacial slip velocity $u_t^{\mathcal S}$ by enforcing tangential-velocity continuity and tangential viscous-stress balance in the local $(\bm e_n,\bm e_t)$ plane. (b) Hierarchical non-uniform Cartesian grid used in the simulations, with progressively coarsened resolution away from the interface.}
    \label{f9}
\end{figure}

\subsection{Numerical validation}

A hierarchical non-uniform Cartesian grid is employed to improve computational efficiency \citep{popinet2015quadtree}, as illustrated in figure~\ref{f9}(b). Here, $R$ denotes the radius of a sphere having the same volume as the ellipsoidal droplet. The computational domain is sufficiently large, with a characteristic extent of $200R$, to minimize the influence of the outer boundaries. The finest grid spacing, $\Delta_{\min}$, is maintained over ten grid layers on either side of the interface. Outside this region, the grid is progressively coarsened: the grid spacing is increased to $4\Delta_{\min}$ within $[-4R,\,6R]\times[-4R,\,4R]\times[-4R,\,4R]$, to $32\Delta_{\min}$ within $[-6R,\,8R]\times[-6R,\,6R]\times[-6R,\,6R]$, and to $64\Delta_{\min}$ within $[-8R,\,12R]\times[-8R,\,8R]\times[-8R,\,8R]$, followed by further coarsening towards the far field.

We first examine grid convergence for the viscous-force ratio in a demanding three-dimensional configuration: an oblate spheroidal droplet with $\chi=2.4$ and $\mu^*=1$ in linear shear flow at $Sr=0.2$ and $Re=800$. In this configuration, the lift is much smaller than the drag, making the lift-force ratio particularly sensitive to numerical errors \citep{zhang2025lift}. Figure~\ref{f10}(a) shows the ratio of the viscous-pressure lift to the viscous-stress lift for finest grid spacings ranging from $\Delta_{\min}=R/20$ to $R/80$. The numerical results converge systematically towards the analytical added-mass coefficient $C_y=0.268$. The relative error decreases from approximately $9.32\%$ at $R/\Delta_{\min}=20$ to $0.63\%$ at $R/\Delta_{\min}=80$. Since this configuration combines the highest Reynolds number and largest aspect ratio considered in the spheroidal parameter scans, we adopt $\Delta_{\min}=R/80$ for the simulations throughout the present study. This convergence test also illustrates the usefulness of the geometric force relation as a stringent benchmark for assessing numerical resolution.

We next validate the hydrodynamic forces against available results for viscous spheroidal droplets. For an oblate spheroid with $\chi=2$ translating along its axis of revolution in uniform flow, \citet{prakash2024translational} obtained semi-analytical Stokes-flow solutions using an infinite-series formulation based on semi-separation of variables. We consider the same configuration at $Re=1$, with the convective terms omitted to recover the creeping-flow solution. The total drag is normalized by $\pi b^2\rho^e U_0^2/2$. As shown in figure~\ref{f10}(b), the present results agree well with the semi-analytical predictions over the viscosity ratios considered. We further examine the lift on the same spheroid in linear shear flow at $Sr=0.2$ and $Re=378$. This corresponds to the case at $Re=300$ in \citet{zhang2025lift}, where the Reynolds number was defined using $2R$ rather than $2b$ as in the present study. The lift coefficient, normalized by $(4/3)\pi ab^2\rho^e U_0m$, where $m$ is the imposed shear rate, also agrees well with the previous results for all viscosity ratios considered.

Finally, we independently validate the numerical evaluation of the added-mass coefficient, which is required for the calculations of non-ellipsoidal configurations discussed in Appendix~\ref{appC}. Following \citet{xiang2022cfd}, the coefficient is extracted from the initial force response to a prescribed constant acceleration from rest. Taking the $x$ direction as an example, a constant inflow acceleration $a_x=10$ is imposed. With the time step fixed at $10^{-4}$, the force is evaluated over the first 40 time steps, after the initial response has stabilized and while viscous effects remain negligible. The added-mass coefficient is then obtained from
\begin{equation}
C_x=
\frac{F^x}{(4/3)\pi ab^2\rho^e a_x}-1,
\label{e_a7}
\end{equation}
where $(4/3)\pi ab^2$ is the volume of the oblate spheroid. The coefficient in the $y$ direction is evaluated in the same manner. We consider oblate spheroids with aspect ratios ranging from $1.2$ to $2.4$ in increments of $0.4$. As shown in figure~\ref{f10}(c), the numerically obtained added-mass coefficients along both directions show excellent agreement with the corresponding analytical values given by the classical potential-flow solution \citep{lamb1932hydrodynamics}. These comparisons validate the numerical procedure used to evaluate added-mass coefficients for the more general geometries considered in Appendix~\ref{appC}.

\begin{figure}
    \centerline{\includegraphics[width=1.0\textwidth]{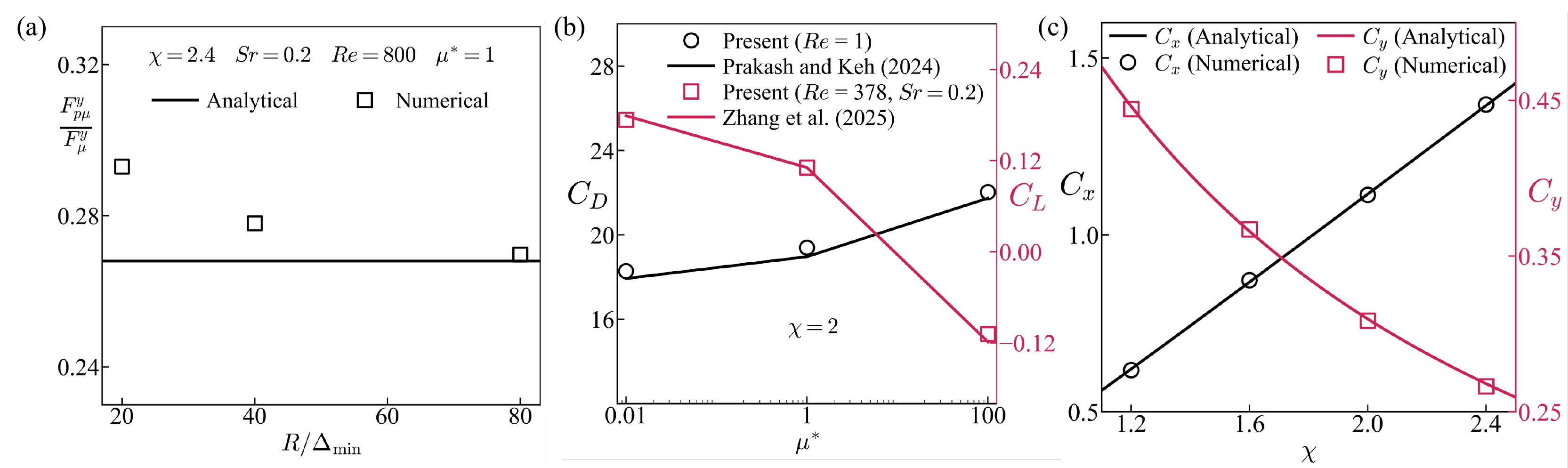}}
    \caption{Numerical validation. (a) Grid-convergence test for the viscous-force ratio associated with the lift on an oblate spheroidal droplet with $\chi=2.4$ and $\mu^*=1$ in linear shear flow at $Sr=0.2$ and $Re=800$. (b) Drag and lift coefficients for an oblate spheroidal droplet with $\chi=2$ and different viscosity ratios, compared with available semi-analytical and numerical results. (c) Numerically evaluated added-mass coefficients along the $x$ and $y$ directions for oblate spheroids with different aspect ratios, compared with the corresponding analytical values.}
    \label{f10}
\end{figure}

\section{Oblate-spheroidal derivation of the axial force relation}
\label{appB}

For completeness, we provide an explicit derivation of the axial viscous-force relation for an oblate spheroid using oblate spheroidal coordinates. Although the general ellipsoidal identity established in the main text encompasses this case, the present derivation makes explicit how the classical spheroidal potential gives rise to the added-mass coefficient in the viscous-force partition.

We consider an oblate spheroid with semi-axes $a$ and $b=c$, aligned with the $x$, $y$ and $z$ directions, respectively, where $x$ is the axis of symmetry. As in the main text, the spheroid is normalized to have the same volume as a unit sphere, such that $a=\chi^{-2/3}$ and $b=\chi^{1/3}$, with the aspect ratio defined as $\chi=b/a>1$. For auxiliary translation along $-\bm e_x$, the corresponding potential is conveniently expressed in the orthogonal oblate spheroidal coordinates $(\alpha,\beta,\gamma)$ \citep{lamb1932hydrodynamics,moore1965velocity}, defined by
\begin{eqnarray}
    x &=& K\alpha\beta, \nonumber\\
    y &=& K\sqrt{(1+\alpha^2)(1-\beta^2)}\cos\gamma, \nonumber\\
    z &=& K\sqrt{(1+\alpha^2)(1-\beta^2)}\sin\gamma,
\end{eqnarray}
where $K=\sqrt{b^2-a^2}=\sqrt{\chi^{2/3}-\chi^{-4/3}}$. The spheroidal interface corresponds to $\alpha=\alpha_0$, where
\begin{equation}
    \alpha_0=\frac{a}{K}=\frac{1}{\sqrt{\chi^2-1}}.
\end{equation}
The auxiliary potential $\phi_x$, satisfying Laplace's equation in the exterior domain, the boundary condition $\nabla\phi_x\cdot\bm n=-\bm e_x\cdot\bm n$ on the interface, and vanishing at infinity, takes the classical form
\begin{equation}
    \phi_x
    =
    K\beta\eta\left(1-\alpha\cot^{-1}\alpha\right),
    \label{eB1_oblate_potential}
\end{equation}
where
\begin{equation}
    \eta=
    \left[
    \cot^{-1}\alpha_0-\frac{\alpha_0}{1+\alpha_0^2}
    \right]^{-1}.
\end{equation}

Since $\phi_x$ is independent of $\gamma$, its gradient is given by
\begin{equation}
    \nabla\phi_x
    =
    \frac{1}{h_\alpha}
    \frac{\partial\phi_x}{\partial\alpha}\bm e_\alpha
    +
    \frac{1}{h_\beta}
    \frac{\partial\phi_x}{\partial\beta}\bm e_\beta,
\end{equation}
where the corresponding Lamé coefficients are
\begin{equation}
    h_\alpha=K\sqrt{\frac{\alpha^2+\beta^2}{1+\alpha^2}},
    \qquad
    h_\beta=K\sqrt{\frac{\alpha^2+\beta^2}{1-\beta^2}}.
\end{equation}
Evaluating the gradient at the interface, $\alpha=\alpha_0$, yields
\begin{equation}
\begin{aligned}
    \nabla\phi_x\big|_{\mathcal S}
    ={}&
    \frac{K\beta\eta}{h_\alpha(\alpha_0,\beta)}
    \left(
    \frac{\alpha_0}{1+\alpha_0^2}
    -\cot^{-1}\alpha_0
    \right)\bm e_\alpha
    \\
    &+
    \frac{K\alpha_0\eta}{h_\beta(\alpha_0,\beta)}
    \left(
    \alpha_0^{-1}-\cot^{-1}\alpha_0
    \right)\bm e_\beta
    \\
    ={}&
    -\frac{K\beta}{h_\alpha(\alpha_0,\beta)}\bm e_\alpha
    +
    C_x\frac{K\alpha_0}{h_\beta(\alpha_0,\beta)}\bm e_\beta,
\end{aligned}
\label{eB2_oblate_gradient}
\end{equation}
where
\begin{equation}
    C_x=\eta\left(\alpha_0^{-1}-\cot^{-1}\alpha_0\right).
\end{equation}
On the other hand, since $\bm e_x=\nabla x$, its representation in the same coordinate system is
\begin{equation}
    \bm e_x\big|_{\mathcal S}
    =
    \frac{K\beta}{h_\alpha(\alpha_0,\beta)}\bm e_\alpha
    +
    \frac{K\alpha_0}{h_\beta(\alpha_0,\beta)}\bm e_\beta.
\end{equation}
Combining this expression with equation~\eqref{eB2_oblate_gradient}, we obtain
\begin{equation}
\begin{aligned}
    \nabla\phi_x\big|_{\mathcal S}
    =
    C_x\bm e_x
    -
    (C_x+1)
    \frac{K\beta}{h_\alpha(\alpha_0,\beta)}
    \bm e_\alpha.
\end{aligned}
\label{eB3_oblate_gradient}
\end{equation}
The second term is normal to the spheroidal surface, since $\alpha=\alpha_0$ defines the interface. It therefore makes no contribution to the surface integral involving the tangential boundary shear stress $\bm\tau$. Substituting equation~\eqref{eB3_oblate_gradient} into the viscous-pressure force representation derived in the main text consequently gives
\begin{equation}
\begin{aligned}
    F_{p\mu}^x
    &=
    \int_{\mathcal S}\bm\tau\cdot\nabla\phi_x\,dS
    \\
    &=
    C_x\int_{\mathcal S}\bm\tau\cdot\bm e_x\,dS
    =
    C_x F_\mu^x.
\end{aligned}
\label{eB4_oblate_force}
\end{equation}
Thus, the axial viscous-force ratio is determined entirely by the spheroidal geometry through $C_x$.

It remains to identify this coefficient with the classical added-mass coefficient. For an oblate spheroid, the corresponding shape factor is
\begin{equation}
    a_0=
    2(1+\alpha_0^2)
    \left(1-\alpha_0\cot^{-1}\alpha_0\right),
\end{equation}
and the added-mass coefficient \citep{lamb1932hydrodynamics} along the symmetry axis is
\begin{equation}
    C_{AM,x}=\frac{a_0}{2-a_0}.
\end{equation}
Using the definitions of $a_0$ and $\eta$, straightforward algebra gives
\begin{equation}
\begin{aligned}
    C_{AM,x}
    &=
    \frac{(1+\alpha_0^2)
    (1-\alpha_0\cot^{-1}\alpha_0)}
    {1-(1+\alpha_0^2)
    (1-\alpha_0\cot^{-1}\alpha_0)}
    \\
    &=
    \frac{\alpha_0^{-1}-\cot^{-1}\alpha_0}
    {\cot^{-1}\alpha_0-\alpha_0/(1+\alpha_0^2)}
    \\
    &=
    \eta\left(\alpha_0^{-1}-\cot^{-1}\alpha_0\right)
    =C_x.
\end{aligned}
\label{eB5_added_mass}
\end{equation}
Equations~\eqref{eB4_oblate_force} and \eqref{eB5_added_mass} therefore establish that
\begin{equation}
    \frac{F_{p\mu}^x}{F_\mu^x}
    =
    C_{AM,x}.
\end{equation}
The same relation holds for prolate spheroids, for which the corresponding auxiliary potential can be obtained using prolate spheroidal coordinates. Alternatively, both cases follow directly from the general ellipsoidal identity established in the main text.

\section{Beyond ellipsoids: composite spheroids and the limits of the identity}
\label{appC}

The exact equivalence established for ellipsoids relies on a specific geometric property: the auxiliary potential must vary linearly with the corresponding coordinate over the entire interface, such that $\nabla_s\phi_d=C_d\nabla_s x_d$. This condition is not generally satisfied by non-ellipsoidal bodies, as also indicated by our tests with distorted bubble and droplet shapes extracted from direct numerical simulations. To examine how the geometric identity is modified beyond the ellipsoidal class, we consider a composite spheroid formed by joining two spheroidal halves with different aspect ratios but a common transverse semi-axis. This configuration provides a controlled departure from a perfect ellipsoid and allows us to examine separately the resulting changes in added mass and viscous-force partitioning.

The front $(x<0)$ and back $(x>0)$ halves have axial semi-axes $a_F$ and $a_B$, respectively, and share a transverse semi-axis $b$. Their aspect ratios are defined as $\chi_F=b/a_F$ and $\chi_B=b/a_B$, with the total volume normalized to that of a unit sphere. Such fore--aft asymmetric geometries are relevant to deformed bubbles \citep{bonnefis2024path}, underwater vehicles \citep{ohh2024effects}, and motile microorganisms \citep{roberts2002gravitaxis}. We first examine the structure of the auxiliary potential and its implications for added mass, before considering the corresponding viscous-force partition.

\subsection{Piecewise surface potential and added mass}

\begin{figure}
    \centerline{\includegraphics[width=1.0\textwidth]{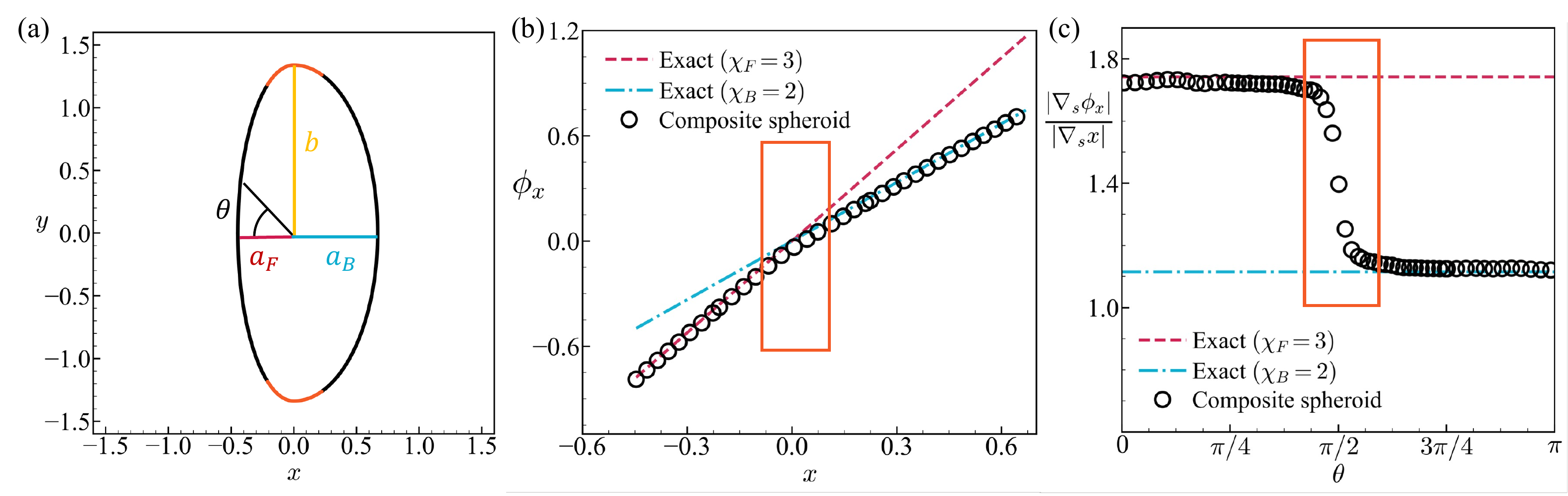}}
    \caption{Auxiliary potential on the interface of a composite oblate spheroid with $\chi_F=3$ and $\chi_B=2$. (a) Meridional cross-section of the geometry, with the orange region indicating the transition region of the potential. (b) Surface potential compared with the corresponding solutions for perfect spheroids having the aspect ratios of the front and back halves. (c) Distribution of $|\nabla_s\phi_x|/|\nabla_s x|$ along the interface, compared with the corresponding values for the perfect spheroids. The transition region in (a) is highlighted by orange boxes in (b) and (c).}
    \label{f6_composite_potential}
\end{figure}

We first consider the auxiliary potential associated with translation along $-\bm e_x$, obtained by solving the potential problem defined in the main text. Figure~\ref{f6_composite_potential}(a) shows the meridional section of a representative composite oblate spheroid with $\chi_F=3$ and $\chi_B=2$. Owing to axisymmetry, the potential distribution over the entire interface can be represented by its variation along the meridional section, parameterized by the angle $\theta$ measured from the front apex.

As shown in figure~\ref{f6_composite_potential}(b), the surface potential approximately follows a piecewise combination of the solutions for the two corresponding perfect spheroids. For each perfect spheroid, the potential varies linearly with $x$ over the interface, with a slope given by its axial added-mass coefficient. Accordingly, the front and back portions of the composite spheroid retain approximately the respective linear relations, with the potential adjusting between them near $x=0$ through a finite transition region. This departure from a globally linear surface potential is more clearly reflected in its tangential gradient. Figure~\ref{f6_composite_potential}(c) shows that $|\nabla_s\phi_x|/|\nabla_s x|$ remains approximately constant over each half, taking the value associated with the corresponding perfect spheroid, but varies across the transition region. The underlying proportionality is a vector relation; only the magnitude ratio is plotted here for clarity.

This piecewise structure provides a basis for approximating the added-mass coefficient of the composite spheroid. Following the surface-integral representation derived in the main text, the added-mass coefficient along $x$ can be expressed as
\begin{equation}
    C_x =
    \frac{\mathcal W_F+\mathcal W_B}
    {\mathcal V_F+\mathcal V_B},
    \label{eC1_am_definition}
\end{equation}
where
\begin{equation}
    \mathcal W_{F/B}
    =
    \int_{\mathcal S_{F/B}}
    \phi_x\,\bm e_x\cdot\bm n\,dS,
    \qquad
    \mathcal V_{F/B}
    =
    \int_{\mathcal S_{F/B}}
    x\,\bm e_x\cdot\bm n\,dS.
\end{equation}
Here, $\mathcal S_F$ and $\mathcal S_B$ denote the front and back portions of the interface, respectively. Neglecting the narrow transition region and approximating the potential on each portion by that of its corresponding perfect spheroid give
\begin{equation}
    \frac{\mathcal W_F}{\mathcal V_F}
    \approx C_x(\chi_F),
    \qquad
    \frac{\mathcal W_B}{\mathcal V_B}
    \approx C_x(\chi_B),
\end{equation}
where $C_x(\chi_{F/B})$ denotes the axial added-mass coefficient of the corresponding perfect spheroid. The overall coefficient is therefore approximated by
\begin{eqnarray}
    C_x
    &\approx&
    \frac{C_x(\chi_F)\mathcal V_F
    +C_x(\chi_B)\mathcal V_B}
    {\mathcal V_F+\mathcal V_B}
    \nonumber\\
    &=&
    \frac{\chi_B}{\chi_F+\chi_B}C_x(\chi_F)
    +
    \frac{\chi_F}{\chi_F+\chi_B}C_x(\chi_B),
    \label{eC2_am_model}
\end{eqnarray}
where $\mathcal V_F/\mathcal V_B=\chi_B/\chi_F$ follows from
$\mathcal V_{F/B}=(2/3)\pi b^2a_{F/B}$, since each portion occupies half the volume of its corresponding perfect spheroid. The same geometrically weighted relation applies to the added-mass coefficient in the transverse direction.

\begin{figure}
    \centerline{\includegraphics[width=1.0\textwidth]{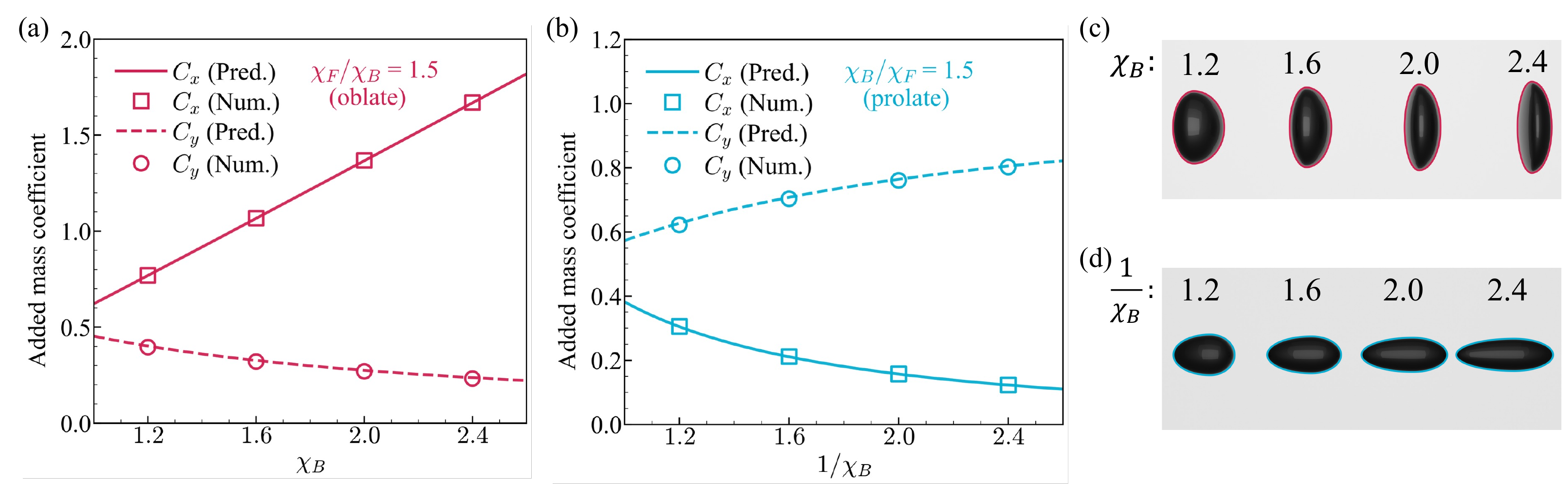}}
    \caption{Added-mass coefficients along the $x$ and $y$ directions for composite spheroids with different combinations of front and back aspect ratios. (a,b) Composite oblate and prolate spheroids, respectively, with the numerical results compared against the geometrically weighted model. (c,d) Corresponding composite geometries considered in (a) and (b).}
    \label{f7_composite_am}
\end{figure}

We assess this approximation using composite oblate and prolate spheroids with $\chi_F/\chi_B=1.5$ and $\chi_B/\chi_F=1.5$, respectively, while varying $\chi_B$ to generate different geometries, as shown in figures~\ref{f7_composite_am}(c) and (d). The added-mass coefficients are evaluated numerically from the initial force response to a prescribed constant acceleration from rest, following \citet{xiang2022cfd}. Figures~\ref{f7_composite_am}(a) and (b) compare the numerical results with the predictions of equation~\eqref{eC2_am_model}. The agreement is excellent for both oblate and prolate configurations, with maximum deviations of approximately $0.34\%$ and $1.53\%$ in the $x$ and $y$ directions, respectively. The larger deviation in the transverse direction can be attributed to the stronger contribution of the transition region: $|\bm e_y\cdot\bm n|$ is substantially larger than $|\bm e_x\cdot\bm n|$ there, making the transverse added-mass coefficient more sensitive to the local departure from the piecewise approximation.

These results show that, although the exact linear relation between the surface potential and the coordinate is lost, the added-mass coefficient can still be accurately approximated by a geometrically weighted combination of the corresponding perfect-spheroid values. We next examine whether an analogous approximation can be established for the viscous-force ratio.

\subsection{Viscous-force decomposition and its limitations}

The viscous-force ratio involves a different weighting mechanism because its surface integrals are weighted by the flow-dependent boundary shear stress. To examine this distinction, we define
\begin{equation}
    \mathcal M_{F/B}
    =
    \int_{\mathcal S_{F/B}}
    \bm\tau\cdot\nabla\phi_x\,dS,
    \qquad
    \mathcal N_{F/B}
    =
    \int_{\mathcal S_{F/B}}
    \bm\tau\cdot\bm e_x\,dS.
\end{equation}
Neglecting the transition region and adopting the same piecewise approximation for the surface potential gradient yield
\begin{equation}
    \frac{\mathcal M_F}{\mathcal N_F}
    \approx C_x(\chi_F),
    \qquad
    \frac{\mathcal M_B}{\mathcal N_B}
    \approx C_x(\chi_B).
\end{equation}
The overall viscous-force ratio can then be approximated as
\begin{equation}
    \frac{F_{p\mu}^x}{F_\mu^x}
    \approx
    \frac{\mathcal N_F}{\mathcal N_F+\mathcal N_B}
    C_x(\chi_F)
    +
    \frac{\mathcal N_B}{\mathcal N_F+\mathcal N_B}
    C_x(\chi_B).
    \label{eC3_force_model}
\end{equation}
Unlike the added-mass model in equation~\eqref{eC2_am_model}, the weights in equation~\eqref{eC3_force_model} are determined by integrals of the boundary shear stress and therefore depend on the flow and interfacial conditions. Thus, even when the potential is approximately piecewise linear, the viscous-force ratio is not determined by geometry alone. Nevertheless, equation~\eqref{eC3_force_model} provides a useful first approximation based on the local spheroidal contributions.

\begin{figure}
    \centerline{\includegraphics[width=1.0\textwidth]{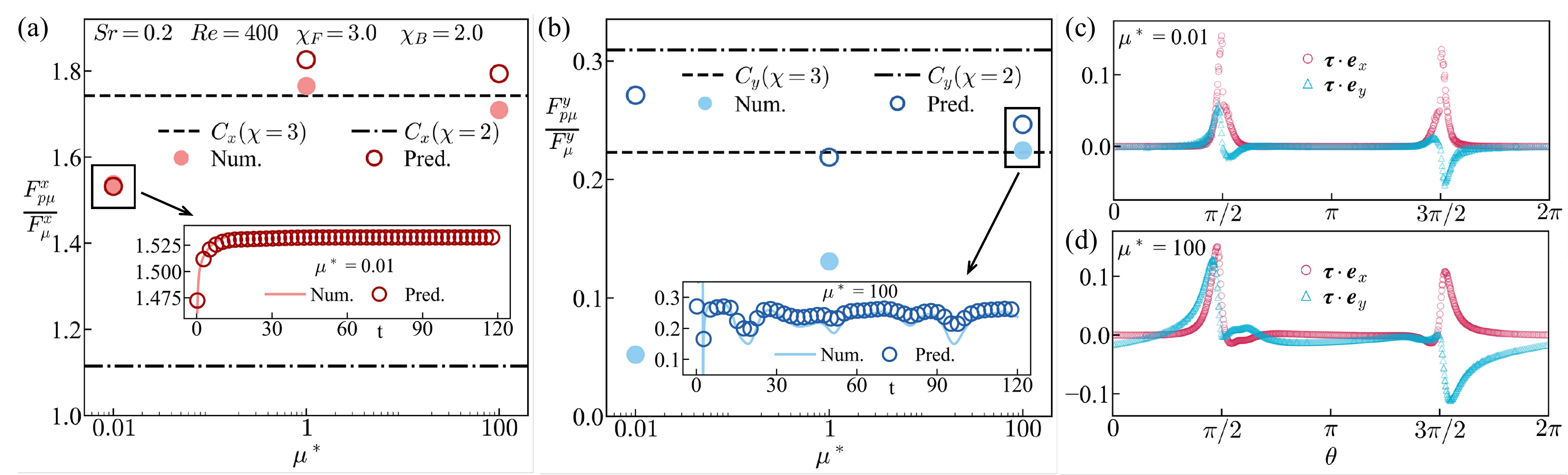}}
    \caption{Viscous-force ratios for a composite spheroid with $\chi_F=3.0$ and $\chi_B=2.0$ in linear shear flow at $Sr=0.2$ and $Re=400$. (a) Viscous-pressure to viscous-stress drag ratio for different viscosity ratios; the inset shows its time history for the bubble case ($\mu^*=0.01$). (b) Corresponding lift ratio; the inset shows its time history for the rigid-particle case ($\mu^*=100$). (c,d) Distributions of $\bm\tau\cdot\bm e_x$ and $\bm\tau\cdot\bm e_y$ along the meridional section for the bubble and rigid-particle cases, respectively.}
    \label{f8_composite_force}
\end{figure}

We test equation~\eqref{eC3_force_model} for a composite spheroid with $\chi_F=3.0$ and $\chi_B=2.0$ in linear shear flow at $Sr=0.2$ and $Re=400$, varying the viscosity ratio. The drag and lift ratios are compared with the corresponding predictions in figures~\ref{f8_composite_force}(a) and (b). Time-averaged ratios are used because the instantaneous values can oscillate in unsteady flows, as illustrated by the insets. For the drag, the model agrees well with the numerical results for the bubble case, while the deviation increases with viscosity ratio, reaching $5.04\%$ at $\mu^*=100$. For the lift, the agreement is less satisfactory, although the deviation decreases with increasing viscosity ratio and reaches a minimum of $9.82\%$ at $\mu^*=100$.

The different levels of agreement can be understood from the local shear-stress distributions. Figures~\ref{f8_composite_force}(c) and (d) show $\bm\tau\cdot\bm e_x$ and $\bm\tau\cdot\bm e_y$ along the meridional section for the bubble ($\mu^*=0.01$) and rigid-particle ($\mu^*=100$) cases, respectively. Here, $\theta$ is measured clockwise from the front apex. Thus, $[0,\pi/2]\cup[3\pi/2,2\pi]$ corresponds to the front spheroid, while $[\pi/2,3\pi/2]$ corresponds to the back spheroid. Both stress components exhibit appreciable magnitudes near the transition region, at $\theta=\pi/2$ and $3\pi/2$, where the piecewise approximation is least accurate.

For the drag, $\bm\tau\cdot\bm e_x$ remains positive over both portions in the bubble case, whereas it becomes negative over the back portion in the rigid-particle case owing to vortex shedding. Consequently, the front and back contributions have the same sign in the former case but partially cancel in the latter. This cancellation amplifies the influence of the neglected transition-region contribution, explaining the larger model deviation at high viscosity ratio.

The lift exhibits a more pronounced sensitivity. Unlike the drag component, $\bm\tau\cdot\bm e_y$ is nearly antisymmetric between the upper ($\theta<\pi$) and lower ($\theta>\pi$) parts of each spheroidal half. A similar distribution is observed for $\bm\tau\cdot\nabla\phi_y$. To illustrate the consequence, consider the front portion. The corresponding approximation implicitly assumes
\begin{equation}
\begin{aligned}
    \frac{
    \displaystyle\int_{\mathcal S_F}
    \bm\tau\cdot\nabla\phi_y\,dS}
    {\displaystyle\int_{\mathcal S_F}
    \bm\tau\cdot\bm e_y\,dS}
    =
    \frac{
    \displaystyle\int_{\mathcal S_F,\,y>0}
    \bm\tau\cdot\nabla\phi_y\,dS
    +
    \displaystyle\int_{\mathcal S_F,\,y<0}
    \bm\tau\cdot\nabla\phi_y\,dS}
    {
    \displaystyle\int_{\mathcal S_F,\,y>0}
    \bm\tau\cdot\bm e_y\,dS
    +
    \displaystyle\int_{\mathcal S_F,\,y<0}
    \bm\tau\cdot\bm e_y\,dS}
    \approx C_y(\chi_F).
\end{aligned}
\end{equation}
However, the nearly antisymmetric distributions cause substantial cancellation between the upper and lower contributions in both the numerator and denominator. The resulting ratio is therefore governed by small residuals and cannot be reliably represented by the added-mass coefficient of the corresponding perfect spheroid. This explains why equation~\eqref{eC3_force_model} and its counterpart in the $y$ direction fail to predict the lift ratio as accurately as the drag ratio. In particular, the predicted lift ratios mostly remain between the added-mass coefficients of the front and back spheroids, whereas the numerical results do not. The larger deviation for the bubble case is consistent with the stronger cancellation between positive and negative contributions.

The composite-spheroid analysis thus identifies the distinction between the two quantities beyond the ellipsoidal class. The added-mass coefficient remains accurately approximated by a geometrically weighted combination of the two spheroidal contributions, whereas the viscous-force ratio retains a direct dependence on the local shear-stress distribution. Transition-region contributions and cancellation between different surface regions can therefore produce appreciable departures from the corresponding weighted prediction. A more accurate model accounting for these effects would require a detailed treatment of the flow-dependent shear-stress distribution and is left for future work.

\end{appen}

\bibliographystyle{jfm}
\bibliography{jfm}



\end{document}